\documentclass[12pt]{article}
\usepackage[utf8]{inputenc}
\usepackage[T1]{fontenc}

\usepackage[english,activeacute]{babel}
\usepackage{natbib}
\usepackage{comment}
\usepackage{float}
\usepackage[hidelinks]{hyperref}
\usepackage{mathrsfs}
\usepackage{enumitem}
\usepackage[font={small,it}]{caption}
\usepackage{amsmath,amsfonts,amsthm,amssymb}
\usepackage{bm,rotating,multirow,dsfont,graphicx}
\usepackage[usenames, dvipsnames]{color}
\usepackage{url}
\usepackage{multicol}
\usepackage{multirow}
\usepackage[T1]{fontenc}
\usepackage{flafter}
\usepackage{appendix}
\usepackage{subfigure}
\usepackage{xcolor}
\usepackage{soul}
\usepackage{setspace}
\usepackage{booktabs}
\usepackage{tabularx}
\usepackage{setspace}

\usepackage{algorithm}
\usepackage{algpseudocode}

\usepackage{tikz}
\usetikzlibrary{arrows.meta}
\usetikzlibrary{positioning}
\usetikzlibrary{calc}

\makeatletter
\def\hlinewd#1{%
	\noalign{\ifnum0=`}\fi\hrule \@height #1 %
	\futurelet\reserved@a\@xhline}
\makeatother
\def\spacingset#1{\renewcommand{\baselinestretch}{#1}\small\normalsize}
\spacingset{1}
\theoremstyle{plain}
\newtheorem{theorem}{Theorem}[section]

\newtheorem{proposition}[theorem]{Proposition}

\theoremstyle{definition}

\newtheorem{example}[theorem]{Example}

\begin{document}

\title{\textbf{The Pairwise Competition Partition Process}}

% \runtitle{The Pairwise Competition Partition Process}
% \runauthor{C. Nosa and J. Sosa}

\date{}

\author{
    Carlos Nosa \\
    Departamento de Matemáticas, \\
    Universidad Nacional de Colombia, Bogotá, Colombia. \\
    \texttt{cnosa@unal.edu.co}
    \and
    Juan Sosa \\
    Departamento de Estadística, \\
    Universidad Nacional de Colombia, Bogotá, Colombia. \\
    \texttt{jcsosam@unal.edu.co}
}

\maketitle

\begin{abstract}
Partition priors play a fundamental role in Bayesian inference
when the number and composition of latent groups are unknown.
We introduce the Pairwise Competition Partition Process (PCPP),
a family of exchangeable random partition priors whose allocation
weights arise from random tournaments among a finite but random
number of potential groups. Two interpretable parameters separately
regulate group capacity and conditional weight heterogeneity.
We establish projective consistency, full support, and almost-sure
saturation, and derive the exchangeable partition probability
function, predictive distributions, and expressions for block
counts and size concentration. To facilitate posterior computation,
we develop a symmetric Dirichlet moment-matching approximation
that preserves the first two conditional moments and expected
concentration and is exact for partitions of at most two
observations. We incorporate this approximation into Bayesian
stochastic block models using a hybrid collapsed Gibbs and
split--merge sampler. Comparisons with five established partition
priors illustrate competitive community recovery and effective
regularization of block proliferation across diverse connectivity
regimes. An application to a Colombian political network reveals
a parsimonious community structure with meaningful institutional
affiliations. The PCPP provides a competition-based framework
for Bayesian modeling of latent structures with an unknown
but finite number of groups.
\end{abstract}

% Optional MSC classification: replace placeholders with relevant codes.
% \begin{keyword}[class=MSC]
% \kwdgroup[type=primary]{\kwd{62F15}}
% \kwdgroup[type=secondary]{\kwd{62-08}}
% \end{keyword}

\noindent
{\it Keywords: Bayesian clustering; Exchangeable random partitions; Mixtures of finite mixtures; Random tournaments; Stochastic block models.}

\spacingset{1.1} % DON'T change the spacing!

\newpage

\section{Introduction}

Random partitions play a fundamental role in Bayesian nonparametric
statistics \citep{MullerEtAl2015, ghosal2017fundamentals,
QuintanaMuellerJaraMacEachern2022}, model-based clustering
\citep{McLachlanEtAl2019, GormleyEtAl2023, Wade2023}, and the
statistical analysis of complex networks \citep{LeeWilkinson2019,
Kolaczyk2020, LiHouWang2024}. By assigning a probability distribution
to the space of partitions of $n$ observations into $K_n \leq n$
nonempty groups, a partition prior jointly determines the number of
groups, the distribution of their sizes, and the allocation of
observations to them \citep{kingman1978representation, pitman1995exchangeable,
pitman2006combinatorial, GnedinPitman2006}. The choice of partition
prior is therefore a fundamental modeling decision, as it encodes
structural assumptions about latent heterogeneity and regulates
posterior inference, particularly when both the number and
composition of the underlying groups are unknown.

The Dirichlet process (DP) \citep{Ferguson1973} and the Pitman--Yor process
(PYP, a two-parameter extension of the DP) \citep{PitmanYor1997} are among
the most well-established stochastic processes in Bayesian nonparametrics. 
Both induce tractable predictive distributions
with size-dependent reinforcement mechanisms that favor larger
clusters. Despite their flexibility, the number of occupied
clusters grows unboundedly with sample size, at a logarithmic
rate under the DP and a polynomial rate under the PYP with
positive discount parameter \citep{pitman2006combinatorial}.
Moreover, when used as mixing distributions, these processes
can yield inconsistent posterior inference on the number of
components in finite-mixture settings
\citep{MillerHarrison2013, MillerHarrison2014}.
These limitations motivate alternative partition priors that
retain probabilistic flexibility while allowing more direct
control over the number and relative sizes of latent groups.

An important alternative is the mixture of finite mixtures (MFM)
framework \citep{Nobile1994, RichardsonGreen1997, GreenRichardson2001, MillerHarrison2018},
which assigns a prior to the number of potential components $M$ and,
conditional on $M=m$, typically assumes symmetric Dirichlet-distributed
allocation weights $\boldsymbol{W}=(W_1,\ldots,W_m)^\top$.
Related constructions include the Gnedin process (GP) \citep{Gnedin2010}
and generalized mixtures of finite mixtures
\citep{FruhwirthSchnatterEtAl2021}, which allow the Dirichlet
concentration parameter to depend on $M$. These approaches accommodate
an unknown but almost surely finite number of groups while preserving
exchangeability and sampling consistency. Moreover, under suitable
identifiability and model specification conditions, finite-mixture
models admit consistent posterior inference on the number of
components \citep{Nobile1994, Miller2023}. Nevertheless, conventional
specifications generate weight heterogeneity through distributions
defined directly on the probability simplex rather than through
explicit interactions among potential groups.

In many applications, including market competition, ecological niche
partitioning, and the organization of social and political systems,
heterogeneity in group sizes may arise from competitive interactions
and relative advantages among groups \citep{Sutton2007, Chesson2000,
Cox1999}. This perspective motivates partition priors in which
allocation probabilities emerge from stochastic competition mechanisms,
naturally connecting random partition theory with paired comparison
models \citep{Thurstone1927, BradleyTerry1952, Luce1959, David1988}
and tournament theory \citep{Moon1968}. Thus, random tournaments provide
a principled mechanism for generating relative dominance scores
while preserving a priori symmetry among competing groups.

Motivated by these considerations, we introduce the
\textit{Pairwise Competition Partition Process} (PCPP), a novel family of
partition priors with a random number of potential groups and
tournament-driven allocation probabilities. The construction involves
two interpretable parameters, $\theta>0$, which determines the
distribution of the number of potential groups through a shifted
Poisson distribution, and $\omega\in[0,1]$, which controls
competition-induced weight heterogeneity. Conditional on the number
of potential groups, allocation weights are defined as convex
combinations of uniform probabilities and normalized random tournament
scores. The PCPP thus provides separate control over cluster capacity
and size heterogeneity while preserving exchangeability among
observations and potential group labels.

Unlike the Dirichlet--multinomial (DM) prior, the PCPP, like the DP,
PYP, GP, and MFM priors, accommodates an unknown number of groups
without imposing a fixed upper bound. In contrast to the unbounded
cluster growth of the DP and PYP \citep{pitman2006combinatorial},
the PCPP ensures almost-sure saturation at a finite but random
number of groups. Although this property is shared with the GP
and MFM priors \citep{Gnedin2010, MillerHarrison2018}, the PCPP
introduces a distinct generative mechanism whereby allocation weights
emerge from pairwise competitions among potential groups. Its bounded
weights regularize cluster-size imbalance, while its interpretable
parameterization allows separate control over cluster capacity and
weight heterogeneity. These properties distinguish the PCPP as a
probabilistically principled alternative for modeling latent structures
with an unknown but finite number of groups.

In this article, we provide a comprehensive theoretical characterization of the PCPP
and develop a moment-matching Dirichlet approximation that enables
computationally tractable posterior inference while preserving its
key probabilistic properties. Building on these developments, we
incorporate the PCPP into Bayesian stochastic block models (SBMs)
\citep{HollandEtAl1983, NowickiSnijders2001, GengEtAl2019,
LegramantiEtAl2022} and develop a hybrid sampling algorithm combining
collapsed Gibbs \citep{Neal2000} and split--merge Metropolis--Hastings
\citep{JainNeal2004} updates. Using a common prior calibration criterion
and decision-theoretic partition estimation
\citep{Binder1978, WadeGhahramani2018}, we compare the PCPP with five
established partition priors (DM, DP, PYP, GP, and MFM) across
diverse connectivity regimes, assessing community recovery, posterior
uncertainty, and predictive performance. Finally, we investigate the
latent community structure of a Colombian political network and assess
its substantive interpretability through political party and
presidential administration affiliations.

The remainder of the article is organized as follows.
Section~\ref{sec:PCPP} reviews the fundamentals of random partitions,
introduces the PCPP, and establishes its main probabilistic properties.
Section~\ref{sec:pcpp-dirichlet-approx} develops a Dirichlet
approximation to the PCPP that facilitates posterior inference
while preserving key structural properties.
Sections~\ref{sec:simulation-study} and~\ref{sec:colombian-politics} present the simulation study and an application
to a Colombian political network, respectively.
Finally, Section~\ref{sec:discussion} discusses the main findings, limitations,
and directions for future research.

\section{The Pairwise Competition Partition Process}\label{sec:PCPP}

This section reviews the fundamentals of random partitions and standard
partition priors before introducing the Pairwise Competition Partition
Process (PCPP) and establishing its key probabilistic properties.

\subsection{Random partitions}

A partition of the set $[n]=\{1,\ldots,n\}$ is a collection
$\boldsymbol{\Pi}=\{B_1,\ldots,B_K\}$ of nonempty, pairwise disjoint
blocks satisfying $\bigcup_{j=1}^{K}B_j=[n]$, where
$K=|\boldsymbol{\Pi}|$ denotes the number of blocks.
A \emph{random partition} is therefore a partition-valued random
variable that provides a probabilistic framework for quantifying
uncertainty about both the number and composition of groups.
For foundational results and comprehensive treatments of random
partitions, see \citet{kingman1978representation},
\citet{pitman1995exchangeable}, \citet{pitman2006combinatorial},
and \citet{Bertoin2006}. Further developments on partition priors
and their role in Bayesian nonparametric inference are discussed
by \citet{GnedinPitman2006}, \citet{MullerQuintana2010},
\citet{LeeEtAl2013}, and \citet{DeBlasiEtAl2015}.

\subsubsection{Exchangeable random partitions}

A random partition $\boldsymbol{\Pi}$ taking values in the space
$\mathcal{P}_{[n]}$ of all partitions of $[n]$ is \emph{exchangeable}
if its distribution is invariant under permutations of the elements,
that is, $p(\boldsymbol{\Pi}=\pi)=p(\boldsymbol{\Pi}=\tau(\pi))$
for every $\pi\in\mathcal{P}_{[n]}$ and permutation $\tau$ of $[n]$,
where $\tau(\pi)$ denotes the partition obtained by applying $\tau$
to each element of every block. Consequently, partition probabilities
depend only on block sizes rather than element labels
\citep{kingman1978representation,pitman1995exchangeable,pitman2006combinatorial}.

For $\pi=\{B_1,\ldots,B_k\}$ with block sizes $n_j=|B_j|$ satisfying
$\sum_{j=1}^k n_j=n$, exchangeability implies
$p(\boldsymbol{\Pi}=\pi)=p(n_1,\ldots,n_k)$, where $p(n_1,\ldots,n_k)$
denotes the \emph{exchangeable partition probability function} (EPPF).
Since block ordering is arbitrary, the EPPF satisfies
$p(n_1,\ldots,n_k)=p(n_{\tau(1)},\ldots,n_{\tau(k)})$ for every
permutation $\tau$ of $\{1,\ldots,k\}$
\citep{pitman1995exchangeable,pitman2006combinatorial}.
While exchangeability entails symmetry among individuals rather than
independence of their allocations, incorporating individual-specific
covariates into the partition prior may violate this symmetry
\citep{MullerQuintanaRosner2011}.

A sequence of random partitions $(\boldsymbol{\Pi}_n)_{n\geq1}$
is \emph{sampling consistent} if the restriction of
$\boldsymbol{\Pi}_{n+1}$ to $[n]$ has the same distribution as
$\boldsymbol{\Pi}_n$, ensuring probabilistic coherence across sample
sizes. Together with exchangeability, this property enables the
representation of random partitions through random block frequencies
\citep{kingman1978representation,pitman2006combinatorial}.

\subsubsection{Gibbs-type random partitions}

Gibbs-type partitions constitute an important class of exchangeable
random partitions whose EPPF factorizes as
$p(n_1,\ldots,n_k)=V_{n,k}\prod_{j=1}^{k}w_{n_j}$, where $V_{n,k}$
depends on the sample size $n$ and number of blocks $k$, and
$(w_j)_{j\geq1}$ assigns weights to block sizes.
Under sampling consistency, the weights admit the canonical
representation $w_j=(1-\sigma)_{j-1}$ for $\sigma<1$, yielding
\begin{equation*}
p(n_1,\ldots,n_k)=V_{n,k}\prod_{j=1}^{k}(1-\sigma)_{n_j-1},
\end{equation*}
where $(x)_m=x(x+1)\cdots(x+m-1)$, with $(x)_0=1$, denotes
the rising factorial. The parameter $\sigma$ regulates block-size
dependence, while the coefficients $(V_{n,k})$ determine the
distribution of the number of blocks for a given $\sigma$.
Moreover, sampling consistency requires $V_{1,1}=1$ and the
backward recursion
\begin{equation*}
V_{n,k}=(n-\sigma k)V_{n+1,k}+V_{n+1,k+1},
\qquad 1\leq k\leq n.
\end{equation*}

This framework encompasses several standard partition priors, including
the Dirichlet--multinomial (DM) \citep{Mosimann1962}, Dirichlet process
(DP) \citep{Ferguson1973}, Pitman--Yor process (PYP) \citep{PitmanYor1997},
Gnedin process (GP) \citep{Gnedin2010}, and mixture of finite mixtures
(MFM) \citep{MillerHarrison2018}, which differ in their discount
parameters and coefficients $V_{n,k}$. Further details on these
priors are provided in Appendix~\ref{app:priors}.

\subsection{Generative construction and random weight properties}

Given $\theta>0$ and $\omega\in[0,1]$, a random partition
$\boldsymbol{\Pi}_n\sim\textsf{PCPP}(\theta,\omega)$ of $[n]$
is generated through the following four steps.

\begin{enumerate}
    \item \textbf{Number of potential groups.}
    Draw $M=1+N$, where $N\sim\textsf{Poisson}(\theta)$, so that
    $M\geq1$ almost surely, $\textsf{E}[M]=1+\theta$, and
    $\textsf{Var}[M]=\theta$.

    \item \textbf{Pairwise competitions.}
    Conditional on $M$, generate independent competitions
    \begin{equation*}
        T_{j,\ell}\mid M\sim_{\mathrm{iid}}
        \textsf{Bernoulli}(1/2),
        \qquad 1\leq j<\ell\leq M,
    \end{equation*}
    where $T_{j,\ell}=1$ indicates that group $j$ defeats group
    $\ell$, and zero otherwise. The total number of victories
    of group $j$ is
    \begin{equation*}
        D_j=\sum_{\ell=j+1}^{M}T_{j,\ell}
        +\sum_{\ell=1}^{j-1}(1-T_{\ell,j}),
        \qquad j=1,\ldots,M,
    \end{equation*}
    with empty sums equal to zero.

    \item \textbf{Allocation probabilities.}
    Assign to each potential group the weight
    \begin{equation*}
        W_j=\frac{1-\omega}{M}
        +\omega\frac{1+2D_j}{M^2},
        \qquad j=1,\ldots,M,
    \end{equation*}
    where $\omega$ interpolates between uniform ($\omega=0$)
    and entirely competition-driven ($\omega=1$) weights.

    \item \textbf{Group allocations.}
    Conditional on $M$ and
    $\boldsymbol{W}=(W_1,\ldots,W_M)^\top$, generate
    \begin{equation*}
        \xi_i\mid M,\boldsymbol{W}\sim_{\mathrm{iid}}
        \textsf{Categorical}(\boldsymbol{W}),
        \qquad i\geq1.
    \end{equation*}
    The first $n$ allocations induce the random partition
    \begin{equation*}
        \boldsymbol{\Pi}_n
        =\{\{i\in[n]:\xi_i=j\}:j=1,\ldots,M\}
        \setminus\{\emptyset\},
    \end{equation*}
    with $K_n=|\boldsymbol{\Pi}_n|$ occupied blocks.
\end{enumerate}

Unlike priors specified directly on the simplex, the PCPP induces
weight heterogeneity through random pairwise competitions, with
$\theta$ controlling the distribution of the number of potential
groups and $\omega$ regulating weight dispersion conditional on $M$.
The construction also accommodates alternative priors on $M$
and nonuniform competition probabilities.

\begin{proposition}[Normalization and positivity]
\label{proposition:simplexW}
For every $M\geq1$ and $\omega\in[0,1]$, the PCPP weights satisfy
$W_j>0$ for $j=1,\ldots,M$ and $\sum_{j=1}^{M}W_j=1$.
\end{proposition}

\begin{proof}
See Appendix~\ref{app:proof:simplexW}.
\end{proof}

Since $0\leq D_j\leq M-1$, conditional on $M$, the weights satisfy
\begin{equation*}
0<
\frac{1-\omega}{M}+\frac{\omega}{M^2}
\leq W_j \leq
\frac{1-\omega}{M}+\frac{\omega(2M-1)}{M^2},
\qquad j=1,\ldots,M.
\end{equation*}
Moreover, $D_j\mid M\sim\textsf{Binomial}(M-1,1/2)$, with
$\textsf{E}[D_j\mid M]=(M-1)/2$ and
$\textsf{Var}[D_j\mid M]=(M-1)/4$.
Together with the dependence induced by pairwise competitions,
these moments yield the following characterization.

\begin{proposition}[Conditional moments of the weights]
\label{proposition:weight-moments}
For $j=1,\ldots,M$,
\begin{equation*}
\textsf{E}[W_j\mid M]=\frac{1}{M}
\quad\text{and}\quad
\textsf{Var}[W_j\mid M]=\frac{\omega^2(M-1)}{M^4}.
\end{equation*}
Furthermore, for distinct $j,\ell\in\{1,\ldots,M\}$,
\begin{equation*}
\textsf{Cov}[W_j,W_\ell\mid M]=-\frac{\omega^2}{M^4}.
\end{equation*}
\end{proposition}

\begin{proof}
See Appendix~\ref{app:proof:weight-moments}.
\end{proof}

Thus, conditional on $M$, the parameter $\omega$ regulates weight
dispersion and the magnitude of pairwise covariance while preserving
uniform mean weights. In particular, $\omega=0$ yields deterministic
uniform weights, whereas $\omega>0$ induces heterogeneous weights
with negative pairwise covariance whenever $M\geq2$.

\subsection{Foundational properties of the induced partition}

The PCPP induces an exchangeable and projectively consistent
family of random partitions with full support on the space of
finite partitions.

\begin{proposition}[Exchangeability]
\label{proposition:exchangeability}
For every $n\geq1$, the random partition $\boldsymbol{\Pi}_n$
induced by the PCPP is exchangeable.
\end{proposition}

\begin{proof}
See Appendix~\ref{app:proof:exchangeability}.
\end{proof}

Consequently, partition probabilities depend only on block sizes
and are characterized by the EPPF derived in
Section~\ref{sec:pcpp-eppf}. Moreover, generating allocations
under a common random environment $(M,\boldsymbol{W})$ ensures
probabilistic coherence across sample sizes.

\begin{proposition}[Projective consistency]
\label{proposition:projective-consistency}
Let $(M,\boldsymbol{W})$ follow the PCPP construction and,
conditional on $(M,\boldsymbol{W})$, generate an infinite
sequence of allocations
\begin{equation*}
\xi_i\mid M,\boldsymbol{W}\sim_{\mathrm{iid}}
\textsf{Categorical}(\boldsymbol{W}),\qquad i\geq1.
\end{equation*}
Then the induced family of random partitions
$(\boldsymbol{\Pi}_n)_{n\geq1}$ is projectively consistent.
\end{proposition}

\begin{proof}
See Appendix~\ref{app:proof:projective-consistency}.
\end{proof}

Furthermore, the unbounded support of $M$, together with the
strict positivity of the allocation weights
(Proposition~\ref{proposition:simplexW}), ensures full support
over finite partitions.

\begin{proposition}[Full support]
\label{proposition:support}
For every $\theta>0$, $\omega\in[0,1]$, and $n\geq1$,
\begin{equation*}
p(\boldsymbol{\Pi}_n=\pi)>0,
\qquad \pi\in\mathcal{P}_{[n]}.
\end{equation*}
\end{proposition}

\begin{proof}
See Appendix~\ref{app:proof:support}.
\end{proof}

Thus, although $K_n\leq\min(n,M)$ almost surely, the PCPP satisfies
$p(K_n=k)>0$ for every $k=1,\ldots,n$. Hence, the number of occupied
blocks is not subject to a deterministic upper bound independent
of the sample size.

\subsection{Exchangeable partition probability function and predictive distribution}
\label{sec:pcpp-eppf}

Let $\pi=\{B_1,\ldots,B_k\}\in\mathcal{P}_{[n]}$ be a partition
with block sizes $n_r=|B_r|$ satisfying $\sum_{r=1}^{k}n_r=n$.
The following proposition characterizes the EPPF induced by the PCPP.

\begin{proposition}[Exchangeable partition probability function]
\label{prop:pcpp-eppf}
Under the PCPP with $\theta>0$ and $\omega\in[0,1]$, the EPPF is
\begin{equation}
\label{eq:pcpp-eppf-explicit-full}
p_{\textsf{PCPP}}(n_1,\ldots,n_k)
=e^{-\theta}\theta^{k-1}
\sum_{j=0}^{\infty}\frac{\theta^j(j+k)}{j!}
\textsf{E}\left[
\prod_{r=1}^{k}(\delta_M+b_MD_r)^{n_r}
\,\middle|\,M=j+k
\right],
\end{equation}
where $\boldsymbol{D}=(D_1,\ldots,D_M)^\top$ is the vector of
victory counts and
\begin{equation*}
\delta_M=\frac{1-\omega}{M}+\frac{\omega}{M^2}
\quad\text{and}\quad
b_M=\frac{2\omega}{M^2}.
\end{equation*}
\end{proposition}

\begin{proof}
See Appendix~\ref{app:proof:pcpp-eppf}.
\end{proof}

When $\omega=0$, the allocation weights are uniform conditional on
$M$, so that $\delta_M=1/M$ and $b_M=0$.
Consequently, \eqref{eq:pcpp-eppf-explicit-full} reduces to
\begin{equation*}
p_{\textsf{PCPP}}(n_1,\ldots,n_k\mid\omega=0)
=e^{-\theta}\theta^{k-1}
\sum_{j=0}^{\infty}\frac{\theta^j}{j!}(j+k)^{1-n}.
\end{equation*}
Thus, when $\omega=0$, the EPPF depends only on $n$ and $k$,
rather than on individual block sizes.

Exchangeability, projective consistency, and full support ensure
that the sequential predictive distribution is well defined
through ratios of consecutive EPPFs.

\begin{proposition}[Predictive distribution]
\label{prop:pcpp-predictive}
Given a realization $\pi=\{B_1,\ldots,B_k\}$ of $\boldsymbol{\Pi}_n$,
the predictive probabilities of assigning individual $n+1$ to an
existing block $B_r$, $r=1,\ldots,k$, or creating a new singleton
block are, respectively,
\begin{align}
p_r
&=\frac{p_{\textsf{PCPP}}(n_1,\ldots,n_r+1,\ldots,n_k)}
{p_{\textsf{PCPP}}(n_1,\ldots,n_k)},
\label{eq:pcpp-predictive-existing}\\
p_{\mathrm{new}}
&=\frac{p_{\textsf{PCPP}}(n_1,\ldots,n_k,1)}
{p_{\textsf{PCPP}}(n_1,\ldots,n_k)}.
\label{eq:pcpp-predictive-new}
\end{align}
These probabilities are strictly positive and satisfy
$\sum_{r=1}^{k}p_r+p_{\mathrm{new}}=1$.
\end{proposition}

\begin{proof}
See Appendix~\ref{app:proof:pcpp-predictive}.
\end{proof}

\subsection{Cluster counts, concentration, and limiting regimes}
\label{sec:pcpp-number-blocks}

\subsubsection{Number of occupied blocks and asymptotic saturation}

Let $N_j(n)=\sum_{i=1}^{n}\mathbb{I}(\xi_i=j)$ denote the
occupation count of potential group $j$, with
$\sum_{j=1}^{M}N_j(n)=n$ almost surely.
The number of occupied blocks is
\begin{equation}
\label{eq:kn-definition}
K_n=\sum_{j=1}^{M}\mathbb{I}(N_j(n)>0),
\qquad 1\leq K_n\leq\min(n,M).
\end{equation}
The following proposition characterizes its distribution and moments.

\begin{proposition}[Distribution and moments of $K_n$]
\label{prop:kn-moments}
Under the PCPP with $\theta>0$ and $\omega\in[0,1]$,
the following results hold.

\begin{enumerate}
    \item[(i)] \textbf{Probability mass function.}
    Conditional on $M$, for $1\leq k\leq\min(n,M)$,
    \begin{equation}
    \label{eq:kn-pmf-conditional}
    p(K_n=k\mid M)
    =\binom{M}{k}
    \sum_{j=0}^{k}(-1)^{k-j}\binom{k}{j}
    \textsf{E}\left[
    \left(\sum_{r=1}^{j}W_r\right)^n
    \,\middle|\,M
    \right],
    \end{equation}
    and zero otherwise. The unconditional probability is
    $p(K_n=k)=\textsf{E}[p(K_n=k\mid M)]$.

    \item[(ii)] \textbf{Expected number of occupied blocks.}
    Conditional on $M$,
    \begin{equation}
    \label{eq:kn-expectation-conditional}
    \textsf{E}[K_n\mid M]
    =M\left\{1-\textsf{E}[(1-W_1)^n\mid M]\right\},
    \end{equation}
    and unconditionally,
    $\textsf{E}[K_n]=\textsf{E}[\textsf{E}[K_n\mid M]]$.

    \item[(iii)] \textbf{Conditional variance.}
    Let $q_j=(1-W_j)^n$ and
    $q_{j,\ell}=(1-W_j-W_\ell)^n$. Then
    \begin{equation}
    \label{eq:kn-variance-conditional}
    \textsf{Var}[K_n\mid M,\boldsymbol{W}]
    =\sum_{j=1}^{M}q_j(1-q_j)
    +2\sum_{1\leq j<\ell\leq M}
    (q_{j,\ell}-q_jq_\ell),
    \end{equation}
    where $q_{j,\ell}-q_jq_\ell$ is the conditional covariance
    between the occupation indicators of groups $j$ and $\ell$.
\end{enumerate}
\end{proposition}

\begin{proof}
See Appendix~\ref{app:proof:kn-moments}.
\end{proof}

Since all allocation weights are strictly positive, every potential
group is eventually occupied almost surely.

\begin{proposition}[Asymptotic saturation]
\label{prop:kn-asymptotic-saturation}
Under the PCPP,
\begin{equation}
\label{eq:kn-asymptotic-saturation}
K_n\xrightarrow[n\to\infty]{\mathrm{a.s.}}M<\infty.
\end{equation}
Consequently, as $n\to\infty$,
\begin{equation*}
\textsf{E}[K_n\mid M]\longrightarrow M
\quad\text{almost surely}
\quad\text{and}\quad
\textsf{E}[K_n]\longrightarrow1+\theta.
\end{equation*}
\end{proposition}

\begin{proof}
See Appendix~\ref{app:proof:kn-saturation}.
\end{proof}

Unlike the logarithmic growth of the DP and the polynomial growth
of the PYP with positive discount, the PCPP saturates at a finite
but random number of blocks, without imposing a deterministic upper
bound independent of the sample size.

\subsubsection{Block sizes, concentration, and singletons}
\label{sec:pcpp-block-sizes}

Conditional on $(M,\boldsymbol{W})$, the occupation counts satisfy
$\boldsymbol{N}(n)=(N_1(n),\ldots,N_M(n))^\top
\sim\textsf{Multinomial}(n,\boldsymbol{W})$, with marginals
$N_j(n)\mid M,\boldsymbol{W}\sim\textsf{Binomial}(n,W_j)$.
Block-size concentration is measured by the Herfindahl--Hirschman
index, which, by the strong law of large numbers, satisfies
\begin{equation}
\label{eq:hhi-definition}
C_n=\sum_{r=1}^{K_n}\left(\frac{n_r}{n}\right)^2
=\sum_{j=1}^{M}\left(\frac{N_j(n)}{n}\right)^2
\xrightarrow[n\to\infty]{\mathrm{a.s.}}
\sum_{j=1}^{M}W_j^2.
\end{equation}

\begin{proposition}[Expected limiting concentration]
\label{prop:concentration}
Under the PCPP, the expected limiting concentration conditional
on $M$ is
\begin{equation}
\label{eq:expected-concentration-conditional}
\textsf{E}\left[\sum_{j=1}^{M}W_j^2\,\middle|\,M\right]
=\frac{1}{M}+\frac{\omega^2(M-1)}{M^3},
\end{equation}
and unconditionally,
\begin{equation}
\label{eq:expected-concentration-unconditional}
\textsf{E}\left[\sum_{j=1}^{M}W_j^2\right]
=\textsf{E}\left[\frac{1}{M}
+\frac{\omega^2(M-1)}{M^3}\right].
\end{equation}
\end{proposition}

\begin{proof}
See Appendix~\ref{app:proof:concentration}.
\end{proof}

For $M\geq2$ and $\omega>0$, pairwise competition increases
expected concentration above its uniform minimum $1/M$ by
$\omega^2(M-1)/M^3$. Thus, $\omega$ regulates block-size
heterogeneity, although its effect on singleton counts depends
jointly on $n$ and $M$.

\begin{proposition}[Expected number of singletons]
\label{prop:singletons}
Let $K_n^{(1)}=\sum_{j=1}^{M}\mathbb{I}(N_j(n)=1)$ denote
the number of singleton blocks in $\boldsymbol{\Pi}_n$.
Conditional on $M$,
\begin{equation}
\label{eq:expected-singletons}
\textsf{E}[K_n^{(1)}\mid M]
=nM\,\textsf{E}[W_1(1-W_1)^{n-1}\mid M].
\end{equation}
\end{proposition}

\begin{proof}
See Appendix~\ref{app:proof:singletons}.
\end{proof}

For $n=2$ and $m\geq2$, this expression reduces to
\begin{equation*}
\textsf{E}[K_2^{(1)}\mid M=m]
=2\left(1-\frac{1}{m}
-\frac{\omega^2(m-1)}{m^3}\right),
\end{equation*}
which is strictly decreasing in $\omega$, illustrating how
competition-induced concentration can discourage singleton
formation.

\subsubsection{Limiting parameter regimes}

The parameters $\theta$ and $\omega$ regulate the distribution
of the potential number of groups and conditional weight
heterogeneity, respectively. Their limiting regimes are as follows.

\begin{itemize}
    \item \textbf{No competition ($\omega=0$).}
    The weights reduce to $W_j=1/M$, yielding a shifted-Poisson
    mixture of uniform finite-allocation models with minimal
    conditional concentration $1/M$.

    \item \textbf{Pure competition ($\omega=1$).}
    The weights become $W_j=(1+2D_j)/M^2$, maximizing
    competition-induced weight dispersion within the PCPP family.

    \item \textbf{Small-$\theta$ limit.}
    For fixed $n$, as $\theta\downarrow0$,
    $p(M=1)=e^{-\theta}\to1$, and hence
    $\boldsymbol{\Pi}_n\xrightarrow{p}\{[n]\}$.

    \item \textbf{Large-$\theta$ limit.}
    For fixed $n$, as $\theta\to\infty$,
    $M\xrightarrow{p}\infty$. Moreover,
    \begin{equation*}
    \max_{1\leq j\leq M}W_j
    \leq\frac{1-\omega}{M}
    +\frac{\omega(2M-1)}{M^2}
    \xrightarrow{p}0.
    \end{equation*}
    Consequently, the probability of any two individuals sharing
    a block vanishes, and
    $\boldsymbol{\Pi}_n\xrightarrow{p}
    \{\{1\},\ldots,\{n\}\}$.
\end{itemize}

These regimes characterize the flexibility of the PCPP in regulating
block counts and sizes. Parameter identifiability from finite
partitions is left for future investigation.

\section{Dirichlet moment-matching approximation}
\label{sec:pcpp-dirichlet-approx}

Although the exact EPPF in Proposition~\ref{prop:pcpp-eppf}
fully characterizes the PCPP, evaluating the joint tournament
moments
\begin{equation*}
\textsf{E}\left[
\prod_{r=1}^{k}(\delta_M+b_MD_r)^{n_r}
\,\middle|\,M
\right],
\end{equation*}
where $\delta_M=(1-\omega)/M+\omega/M^2$,
$b_M=2\omega/M^2$, and $D_r$ denotes the number of victories
of potential group $r$, becomes computationally demanding as
the number of potential groups and the orders of the moments
increase. To facilitate scalable posterior inference, we
approximate the discrete conditional distribution of the
allocation weights $\boldsymbol{W}$ given $M$ by a symmetric
Dirichlet distribution while retaining the original shifted
Poisson prior on $M$. Specifically,
\begin{equation}
\label{eq:pcpp-dirichlet-prior}
\widetilde{\boldsymbol{W}}\mid M=m
\sim\textsf{Dirichlet}(\alpha_m,\ldots,\alpha_m),
\qquad m\geq2,
\end{equation}
where $\alpha_m>0$ is determined by matching the conditional
moments of the exact PCPP weights. For $m=1$, we set
$\widetilde{W}_1=1$ deterministically.

\subsection{Moment matching and concentration parameter}

The concentration parameter $\alpha_m$ is determined by matching
the first two conditional moments of the exact PCPP weights.

\begin{proposition}[Moment-matching concentration parameter]
\label{prop:pcpp-alpha-m}
For $m\geq2$ and $\omega\in(0,1]$, matching the conditional
variance of $\widetilde{W}_j$ to that of $W_j$ uniquely yields
\begin{equation}
\label{eq:pcpp-alpha-m}
\alpha_m=\frac{m}{\omega^2}-\frac{1}{m}.
\end{equation}
This choice preserves the conditional mean and variance,
\begin{equation*}
\textsf{E}[\widetilde{W}_j\mid M=m]=\frac{1}{m}
\quad\text{and}\quad
\textsf{Var}[\widetilde{W}_j\mid M=m]
=\frac{\omega^2(m-1)}{m^4},
\end{equation*}
as well as the pairwise covariance
\begin{equation*}
\textsf{Cov}[\widetilde{W}_j,\widetilde{W}_\ell\mid M=m]
=-\frac{\omega^2}{m^4},
\qquad j\neq\ell.
\end{equation*}
When $\omega=0$, the limiting case $\alpha_m\to\infty$
recovers the deterministic uniform weights
$\widetilde{W}_j=W_j=1/m$.
\end{proposition}

\begin{proof}
See Appendix~\ref{app:proof:alpha-m}.
\end{proof}

Although moment matching preserves the conditional mean vector
and covariance matrix, it does not generally preserve
higher-order moments. Since
$D_j\mid M=m\sim\textsf{Binomial}(m-1,1/2)$
is symmetric and $W_j$ is an affine function of $D_j$,
\begin{equation*}
\textsf{E}\left[
\left(W_j-\frac{1}{m}\right)^3
\,\middle|\,M=m
\right]=0.
\end{equation*}
In contrast, the Dirichlet approximation has marginal distribution
$\widetilde{W}_j\mid M=m
\sim\textsf{Beta}(\alpha_m,(m-1)\alpha_m)$,
whose third central moment under \eqref{eq:pcpp-alpha-m} is
\begin{equation*}
\textsf{E}\left[
\left(\widetilde{W}_j-\frac{1}{m}\right)^3
\,\middle|\,M=m
\right]
=\frac{2(m-1)(m-2)\omega^4}
{m^5(m^2+\omega^2)}.
\end{equation*}
Thus, for $m\geq3$ and $\omega>0$, the Dirichlet approximation
exhibits positive marginal skewness, whereas the exact PCPP
weights are symmetric. For $m=2$, both marginal distributions
are symmetric but differ in higher-order moments.

\subsection{Approximate EPPF and predictive distribution}

Replacing $\boldsymbol{W}$ with $\widetilde{\boldsymbol{W}}$
eliminates the need to evaluate joint tournament moments,
yielding closed-form expressions for the conditional EPPF
and predictive probabilities, and infinite-series representations
for their marginal counterparts. These expressions facilitate
posterior inference through collapsed Gibbs and split--merge updates.

\begin{proposition}[Approximate EPPF under Dirichlet moment matching]
\label{prop:pcpp-dirichlet-eppf}
Let $\pi=\{B_1,\ldots,B_k\}\in\mathcal{P}_{[n]}$ have block
sizes $n_r=|B_r|$, $r=1,\ldots,k$.
For $m\geq\max(2,k)$ and $\omega\in(0,1]$, the conditional
EPPF under the Dirichlet approximation is
\begin{equation}
\label{eq:pcpp-dirichlet-eppf-gamma}
\widetilde{p}_{\textsf{D}}(n_1,\ldots,n_k\mid M=m)
=\frac{m_{(k)}\Gamma(m\alpha_m)}{\Gamma(m\alpha_m+n)}
\prod_{r=1}^{k}
\frac{\Gamma(\alpha_m+n_r)}{\Gamma(\alpha_m)}.
\end{equation}
For numerical evaluation, define
\begin{equation*}
c_m=\frac{1}{m\alpha_m}
=\frac{\omega^2}{m^2-\omega^2},
\qquad m\geq2.
\end{equation*}
Then \eqref{eq:pcpp-dirichlet-eppf-gamma} admits the equivalent
product representation
\begin{equation}
\label{eq:pcpp-dirichlet-eppf-product}
\widetilde{p}_{\textsf{D}}(n_1,\ldots,n_k\mid M=m)
=\frac{m_{(k)}}{m^n}
\frac{\prod_{r=1}^{k}\prod_{i=0}^{n_r-1}(1+mc_mi)}
{\prod_{i=0}^{n-1}(1+c_mi)},
\end{equation}
which facilitates stable computation on the logarithmic scale.
Setting $c_1=0$ by convention, this representation holds for
every $m\geq k$ and $\omega\in[0,1]$, and the conditional EPPF
is zero when $m<k$.

Marginalizing over the shifted Poisson prior on $M$ yields
the unconditional approximate EPPF
\begin{equation}
\label{eq:pcpp-dirichlet-eppf-marginal}
\widetilde{p}_{\textsf{PCPP}}(n_1,\ldots,n_k)
=e^{-\theta}\theta^{k-1}
\sum_{j=0}^{\infty}
\frac{\theta^j}{(j+k-1)!}
\widetilde{p}_{\textsf{D}}(n_1,\ldots,n_k\mid M=j+k).
\end{equation}
\end{proposition}

\begin{proof}
See Appendix~\ref{app:proof:dirichlet-eppf}.
\end{proof}

When $\omega=0$, $c_m=0$ and
$\widetilde{p}_{\textsf{D}}(n_1,\ldots,n_k\mid M=m)
=m_{(k)}/m^n$, so the approximation recovers the exact PCPP.
For $\omega>0$, ratios of consecutive conditional EPPFs yield
a finite P\'olya urn scheme with reinforcement determined by
$c_m$.

\begin{proposition}[Approximate predictive distribution]
\label{prop:pcpp-dirichlet-predictive}
Given a realization $\pi=\{B_1,\ldots,B_k\}$ of
$\boldsymbol{\Pi}_n$ and conditional on $M=m\geq k$,
the approximate predictive probabilities of assigning individual
$n+1$ to an existing block $B_r$, $r=1,\ldots,k$, or creating
a new singleton block are, respectively,
\begin{align}
\widetilde{p}_r(m)
&=\frac{1/m+c_mn_r}{1+c_mn},
\label{eq:dirichlet-predictive-existing}\\
\widetilde{p}_{\mathrm{new}}(m)
&=\frac{1-k/m}{1+c_mn}.
\label{eq:dirichlet-predictive-new}
\end{align}
These probabilities satisfy
$\sum_{r=1}^{k}\widetilde{p}_r(m)
+\widetilde{p}_{\mathrm{new}}(m)=1$.

The marginal predictive probabilities follow by averaging
over the posterior distribution of $M$,
\begin{equation*}
\widetilde{p}_r
=\sum_{m=k}^{\infty}\widetilde{p}_r(m)q_m
\quad\text{and}\quad
\widetilde{p}_{\mathrm{new}}
=\sum_{m=k}^{\infty}\widetilde{p}_{\mathrm{new}}(m)q_m,
\end{equation*}
where
\begin{equation*}
q_m
=\widetilde{p}_{\textsf{D}}(M=m\mid\boldsymbol{\Pi}_n=\pi)
=\frac{p(M=m)
\widetilde{p}_{\textsf{D}}(n_1,\ldots,n_k\mid M=m)}
{\widetilde{p}_{\textsf{PCPP}}(n_1,\ldots,n_k)},
\qquad m\geq k.
\end{equation*}
\end{proposition}

\begin{proof}
See Appendix~\ref{app:proof:dirichlet-predictive}.
\end{proof}

Thus, the Dirichlet approximation replaces the evaluation of
joint tournament moments with products of elementary terms
and summation over $M$, substantially simplifying the
computation of partition probabilities and predictive updates.

\subsection{Theoretical properties, approximation error, and numerical illustration}

The Dirichlet approximation defines a valid random partition model
that preserves key structural and moment properties of the exact
PCPP while simplifying posterior computation.

\begin{itemize}
    \item \textbf{Exchangeability and projective consistency.}
    The induced family of random partitions
    $(\widetilde{\boldsymbol{\Pi}}_n)_{n\geq1}$ remains
    exchangeable and projectively consistent, since allocations
    are conditionally iid given $(M,\widetilde{\boldsymbol{W}})$.

    \item \textbf{Exactness at the boundary and for small samples.}
    When $\omega=0$, $c_m=0$ and
    \eqref{eq:pcpp-dirichlet-eppf-product} reduces to
    \begin{equation*}
    \widetilde{p}_{\textsf{D}}(n_1,\ldots,n_k\mid M=m)
    =\frac{m_{(k)}}{m^n},
    \end{equation*}
    recovering the exact PCPP with uniform allocation weights.
    Moreover, the approximation is exact for $n\leq2$ throughout
    the parameter space, since it preserves all conditional
    first- and second-order moments of $\boldsymbol{W}$.

    \item \textbf{Preservation of expected concentration.}
    Moment matching preserves the expected limiting
    Herfindahl--Hirschman concentration in
    \eqref{eq:expected-concentration-conditional},
    \begin{equation*}
    \textsf{E}\left[
    \sum_{j=1}^{m}\widetilde{W}_j^2
    \,\middle|\,M=m
    \right]
    =\frac{1}{m}+\frac{\omega^2(m-1)}{m^3}.
    \end{equation*}
    Consequently, both models also have identical unconditional
    expected limiting concentration.

    \item \textbf{Truncation error bound.}
    Truncating the series in
    \eqref{eq:pcpp-dirichlet-eppf-marginal} to $M\leq L$,
    with $L\geq k$, incurs an absolute error bounded uniformly
    over partitions and $\omega\in[0,1]$ by
    \begin{equation*}
    p(M>L)=1-e^{-\theta}
    \sum_{j=0}^{L-1}\frac{\theta^j}{j!},
    \end{equation*}
    since every conditional EPPF takes values in $[0,1]$.
\end{itemize}

Conditional on $M=m\geq2$ and for $\omega>0$, the exact PCPP
assigns probability mass to a finite subset of $\Delta^{m-1}$
containing at most $2^{\binom{m}{2}}$ distinct weight vectors,
whereas the Dirichlet approximation has a continuous density
on the interior of the simplex. Although the first two
conditional moments agree, discrepancies may arise from
third- and higher-order joint moments whenever $n\geq3$.
The practical relevance of these discrepancies depends on
$(n,\theta,\omega)$ and the partition characteristics of interest.
The following numerical illustration assesses their magnitude.

\begin{example}[Numerical illustration of the PCPP and its
Dirichlet approximation]
\label{ex:pcpp-numerical}

To assess approximation accuracy and the effect of $\omega$,
we generate $100{,}000$ independent partitions of size $n=50$
under each model. Let $L_n=\max_{1\leq r\leq K_n}n_r$ denote
the largest block size.

Under the baseline configuration $\theta=5$ and $\omega=0.5$,
Table~\ref{tab:pcpp-baseline} shows close agreement between
the exact and approximate PCPP in the number of occupied
blocks $K_n$ and the largest block size $L_n$.
In particular, the Monte Carlo estimates of $\textsf{E}[L_n/n]$
differ by less than $0.001$.
Figures~\ref{fig:pcpp-number-blocks}
and~\ref{fig:pcpp-largest-block} illustrate the agreement
between their empirical distributions.

\begin{table}[ht]
\centering
\caption{Monte Carlo summaries for the exact and approximate
PCPP with $n=50$, $\theta=5$, and $\omega=0.5$.}
\label{tab:pcpp-baseline}
\begin{tabular}{lcc}
\hline
Statistic & Approximate PCPP & Exact PCPP \\
\hline
$\textsf{E}[K_n]$     & 5.98565  & 5.97028  \\
$\textsf{SD}[K_n]$    & 2.20616  & 2.20699  \\
$\textsf{E}[L_n]$     & 14.51246 & 14.55947 \\
$\textsf{E}[L_n/n]$   & 0.29025  & 0.29119  \\
\hline
\end{tabular}
\end{table}

\begin{figure}[ht]
\centering
\includegraphics[width=0.85\textwidth]
{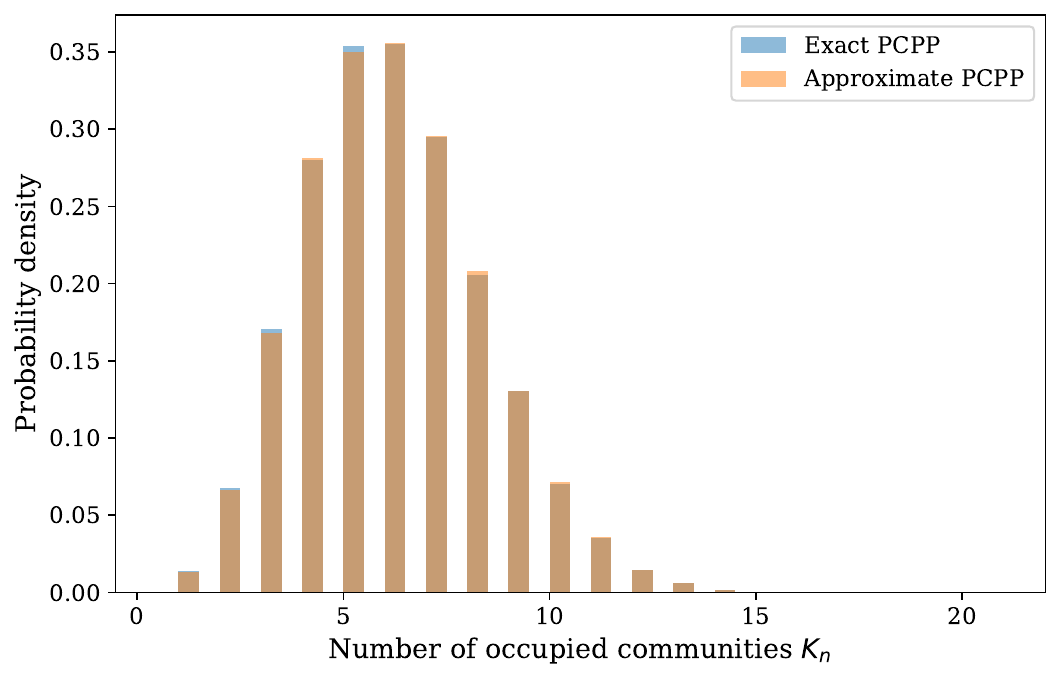}
\caption{Empirical distributions of the number of occupied
blocks under the exact and approximate PCPP with $n=50$,
$\theta=5$, and $\omega=0.5$.}
\label{fig:pcpp-number-blocks}
\end{figure}

\begin{figure}[ht]
\centering
\includegraphics[width=0.85\textwidth]
{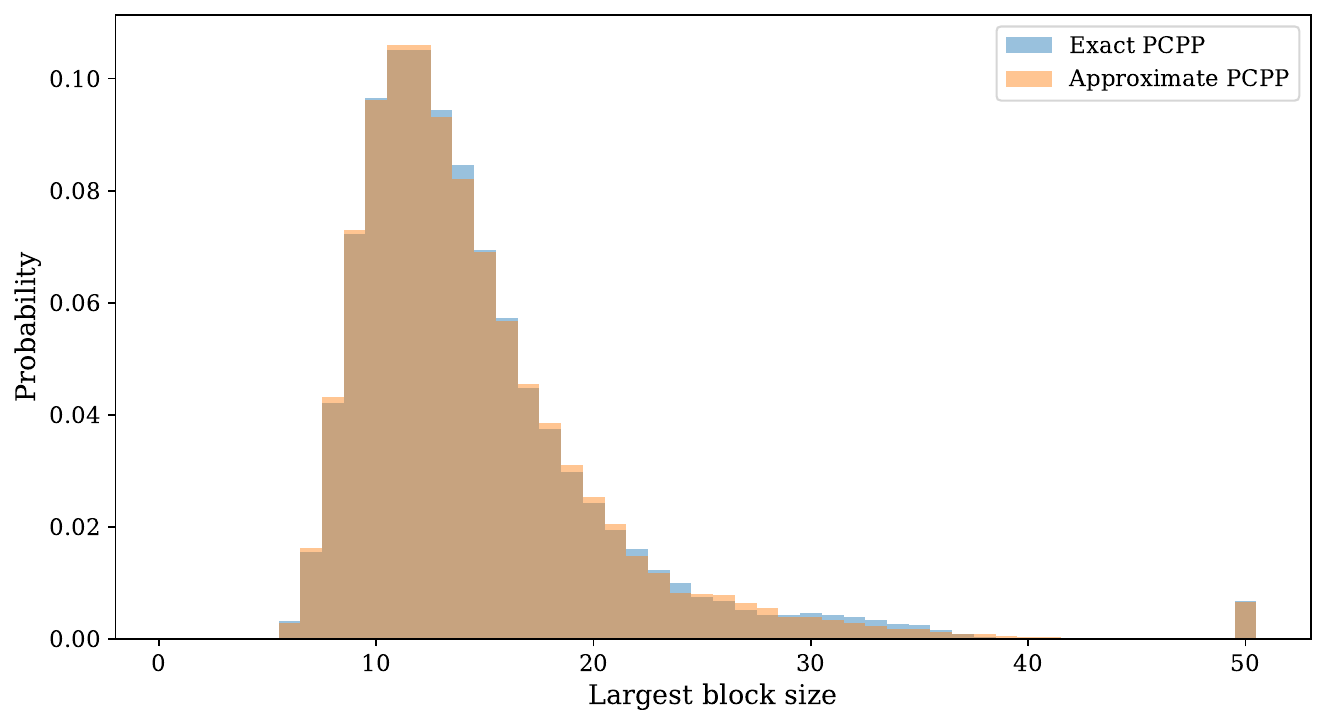}
\caption{Empirical distributions of the largest block size
under the exact and approximate PCPP with $n=50$, $\theta=5$,
and $\omega=0.5$.}
\label{fig:pcpp-largest-block}
\end{figure}

Next, fixing $n=50$ and $\theta=5$, we vary
$\omega\in\{0,0.1,\ldots,1\}$, generating $100{,}000$
partitions per model and configuration.
Figure~\ref{fig:pcpp-omega-sensitivity} shows that
$\textsf{E}[K_n]$ remains close to six across the range
of $\omega$, whereas $\textsf{E}[L_n/n]$ increases from
approximately $0.273$ at $\omega=0$ to $0.330$ at $\omega=1$.
Thus, for this configuration, increasing $\omega$ primarily
affects block-size heterogeneity rather than the number of
occupied blocks. Across the configurations considered,
the Dirichlet approximation closely tracks the exact PCPP.

\begin{figure}[!htb]
\centering
\includegraphics[width=0.485\textwidth]
{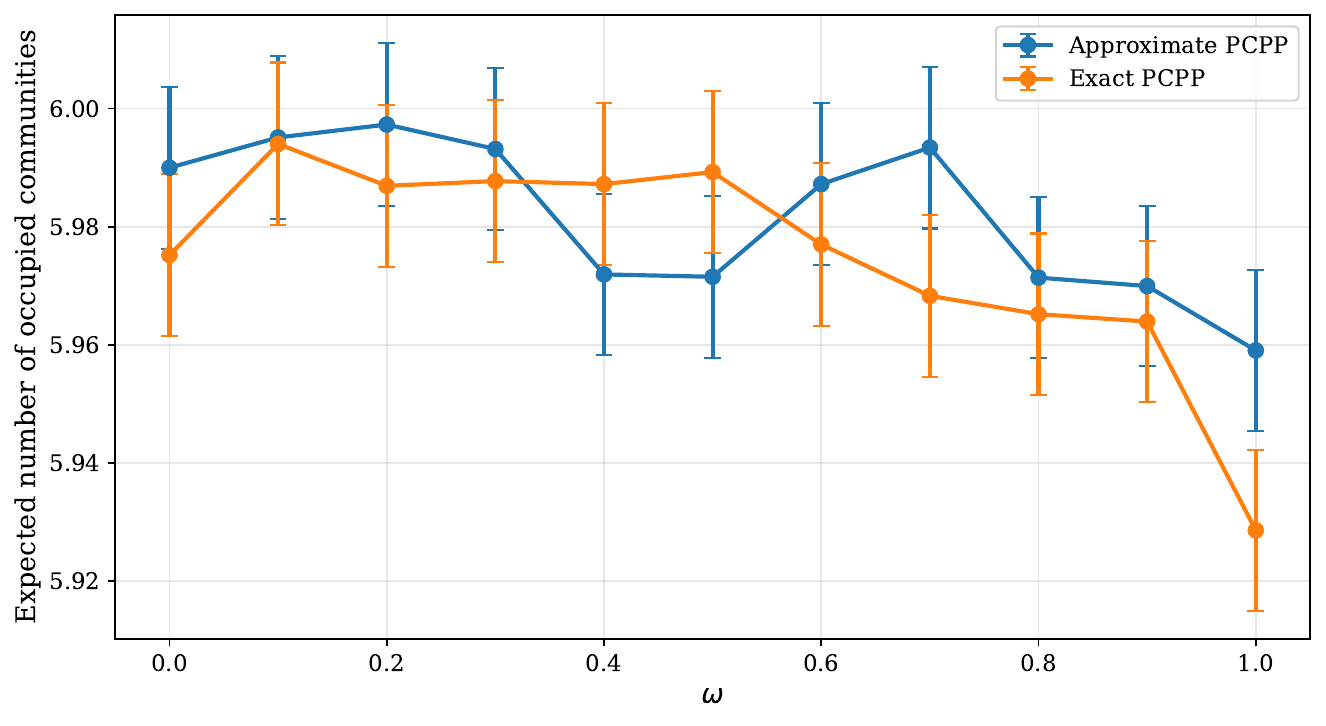}
\includegraphics[width=0.485\textwidth]
{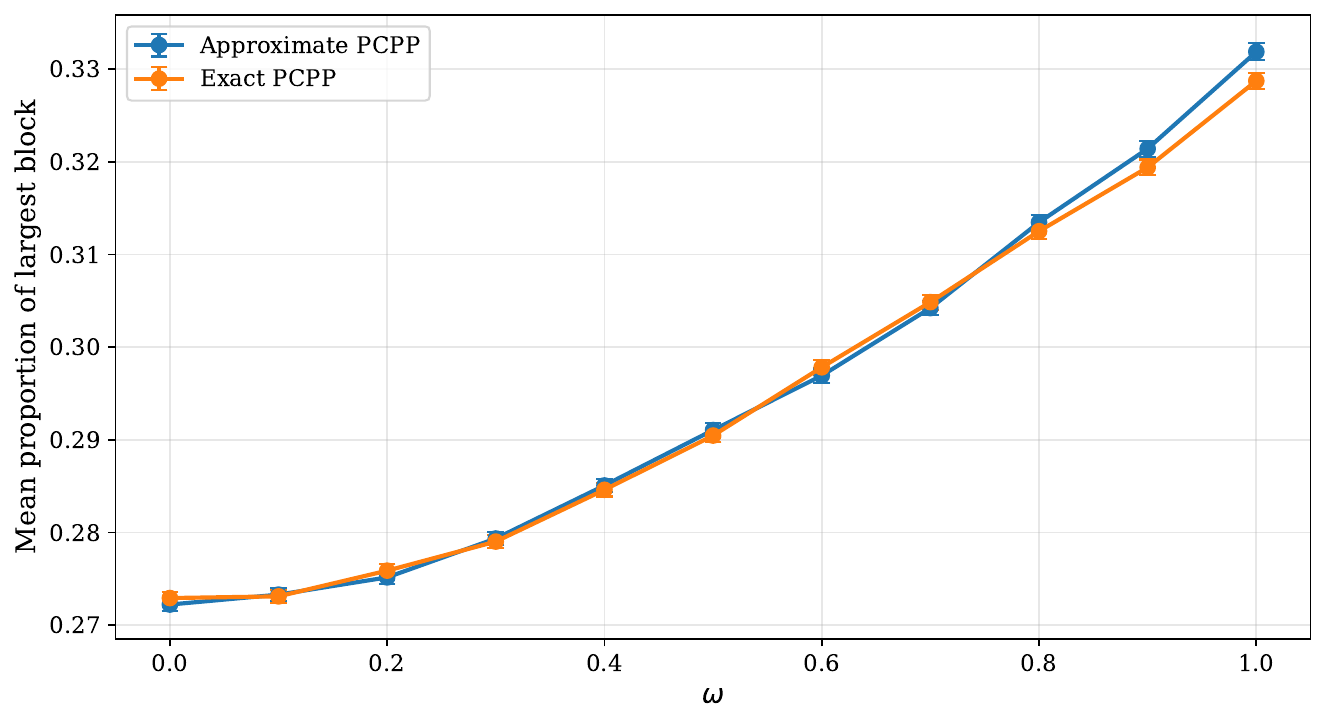}
\caption{Sensitivity of the partition structure to $\omega$
under the exact and approximate PCPP with $n=50$ and $\theta=5$.
The left panel shows the expected number of occupied blocks,
and the right panel shows the expected proportion of observations
in the largest block, with $95\%$ Monte Carlo confidence
intervals.}
\label{fig:pcpp-omega-sensitivity}
\end{figure}

\end{example}

These results provide numerical evidence that the Dirichlet
approximation preserves relevant partition characteristics
under the configurations considered, supporting its use in
posterior inference through
\eqref{eq:pcpp-dirichlet-eppf-product}
and \eqref{eq:dirichlet-predictive-existing}--
\eqref{eq:dirichlet-predictive-new}.

\section{Simulation study}
\label{sec:simulation-study}

This section evaluates the finite-sample performance of the PCPP
within the Bayesian stochastic block model (SBM)
\citep{HollandEtAl1983,NowickiSnijders2001,LegramantiEtAl2022}.
Appendix~\ref{app:SBMs} details the model specification, collapsed
posterior distribution, and Markov chain Monte Carlo (MCMC)
algorithms \citep{GamermanEtAl2026}, including the proposed hybrid
sampler, which combines collapsed Gibbs updates \citep{Neal2000}
with split--merge Metropolis--Hastings moves \citep{JainNeal2004}.

We assess community recovery and estimation of the number of
communities relative to five established partition priors, namely
the Dirichlet process (DP), Pitman--Yor process (PYP),
Dirichlet--multinomial (DM), Gnedin process (GP), and mixture of
finite mixtures (MFM), reviewed in Appendix~\ref{app:priors}.

Throughout the simulation study and real-data application, we
employ the Dirichlet approximation developed in
Section~\ref{sec:pcpp-dirichlet-approx} to facilitate scalable
posterior inference. Thus, the MCMC samplers target the collapsed
posterior induced by $\widetilde{p}_{\textsf{PCPP}}$ rather than
the exact PCPP prior, modifying only the partition prior while
retaining the collapsed likelihood and the MCMC transition
mechanisms.

\subsection{Network design and prior calibration}

We generate simple, undirected, binary networks with $n=50$ nodes
partitioned into $K_0=5$ latent communities of sizes
$(n_1,\ldots,n_5)=(10,5,13,15,7)$. To assess performance under
different connectivity structures and levels of community
separation, we consider three symmetric baseline block
probability matrices $\mathbf{P}_{\mathrm{base}}
=(p_{r,s})\in[0.25,0.75]^{K_0\times K_0}$.

\begin{itemize}
    \item \textbf{Horizontal (assortative).}
    Within-block probabilities are $0.75$ and between-block
    probabilities are $0.25$.

    \item \textbf{Vertical (disassortative).}
    Within-block probabilities are $0.25$, whereas between-block
    probabilities vary between $0.55$ and $0.75$.

    \item \textbf{Mixed.}
    The first two blocks are assortative ($p_{1,1}=p_{2,2}=0.75$),
    the third and fourth form a disassortative pair
    ($p_{3,4}=p_{4,3}=0.75$ and $p_{3,3}=p_{4,4}=0.25$),
    and the fifth exhibits hub-like connectivity with probability
    $0.50$ to all blocks, including itself. All remaining
    probabilities are $0.25$.
\end{itemize}

\begin{figure*}[ht]
    \centering
    \includegraphics[width=\textwidth]
    {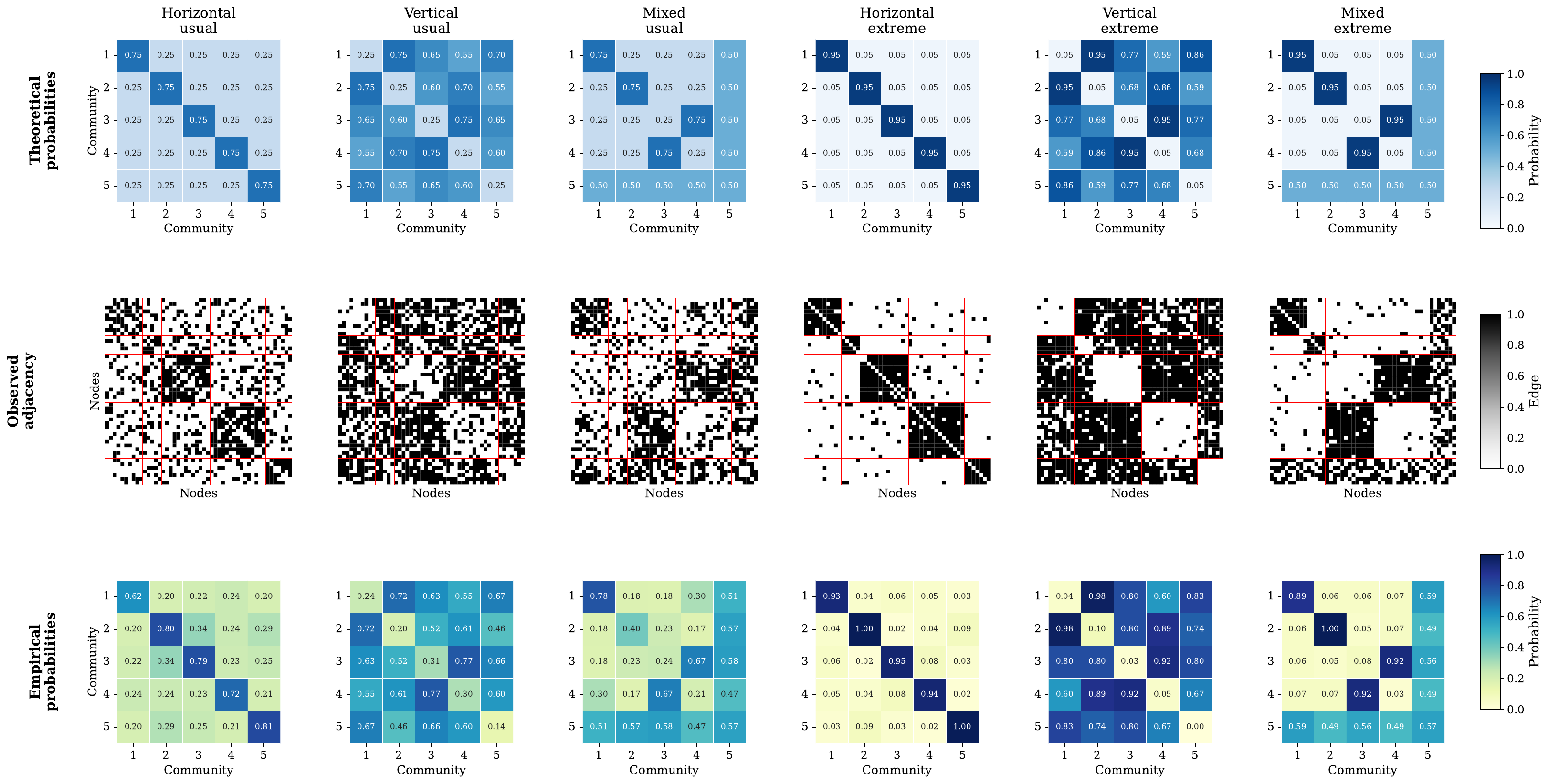}
    \caption{Simulation scenarios. Rows display the theoretical
    block probability matrices, simulated adjacency matrices,
    and empirical block densities, respectively. Columns
    correspond to the three connectivity patterns under
    moderate and strong separation.}
    \label{fig:sbm-scenarios}
\end{figure*}

Each baseline matrix is rescaled entrywise to
$[p_{\mathrm{low}},p_{\mathrm{high}}]$ through
\begin{equation*}
p_{r,s}
=p_{\mathrm{low}}
+\frac{p_{r,s}^{\mathrm{base}}-0.25}{0.75-0.25}
(p_{\mathrm{high}}-p_{\mathrm{low}}).
\end{equation*}
We consider moderate (\textit{usual}) separation with
$(p_{\mathrm{low}},p_{\mathrm{high}})=(0.25,0.75)$
and strong (\textit{extreme}) separation with
$(p_{\mathrm{low}},p_{\mathrm{high}})=(0.05,0.95)$.
Crossing the three connectivity patterns with both separation
regimes yields six simulation scenarios.
Figure~\ref{fig:sbm-scenarios} displays the theoretical block
probabilities, simulated adjacency matrices ordered by true
community memberships, and corresponding empirical block densities.

To improve comparability across partition priors, hyperparameters
are selected to target a prior expected number of occupied
blocks $\textsf{E}[K_{50}]=K_0=5$.
Calibration is performed numerically using the corresponding
prior expectations, fixing $\sigma=0.01$ for the PYP, $K=30$
for the DM, $p_K(m)=1/30$ for $m=1,\ldots,30$ for the MFM,
and $\omega=0.5$ for the PCPP.
For the GP, a Monte Carlo grid search over $\gamma\in(0,1)$
yielded $\gamma=0.66$, with an estimated expected block
count of $5.45$.

\subsection{Posterior inference, point estimation, and evaluation metrics}

Posterior inference is performed using the hybrid MCMC sampler
described in Appendix~\ref{app:SBMs}, combining collapsed Gibbs
sweeps and split--merge moves with Gibbs selection probability
$p_G=0.05$ and independent connection probability priors
$\theta_{h,\ell}\sim_{\mathrm{ind}}\textsf{Beta}(1,1)$.
Each chain is initialized at the single-block partition and
run for $100{,}000$ iterations, discarding the first $10{,}000$
as burn-in and retaining $S=1{,}000$ draws through thinning
at intervals of $90$ iterations.
Applying the six partition priors to the six network scenarios
yields $36$ MCMC runs, with reported effective sample sizes
of at least $60\%$ of the retained draws.

To summarize the posterior distribution independently of block
labels, we compute the posterior similarity matrix
$\mathbf{P}^{\mathrm{sim}}\in[0,1]^{n\times n}$, with entries
\begin{equation*}
p_{i,j}^{\mathrm{sim}}
=\frac{1}{S}\sum_{s=1}^{S}
\mathbb{I}(\xi_i^{(s)}=\xi_j^{(s)}),
\end{equation*}
where $\boldsymbol{\xi}^{(s)}$ denotes the allocation vector
associated with posterior draw $s$.
A point estimate $\widehat{\boldsymbol{\xi}}$ is obtained by
minimizing the posterior expected Binder loss with equal
misclassification costs \citep{Binder1978}
\begin{equation*}
\widehat{\boldsymbol{\xi}}
=\arg\min_{\boldsymbol{\xi}}
\sum_{1\leq i<j\leq n}
\left|
\mathbb{I}(\xi_i=\xi_j)-p_{i,j}^{\mathrm{sim}}
\right|.
\end{equation*}
The minimization is restricted to the distinct partitions
visited by the MCMC chain, augmented with partitions obtained
through average-linkage hierarchical clustering of the
dissimilarity matrix with entries $1-p_{i,j}^{\mathrm{sim}}$.

Performance is assessed along three complementary dimensions.

\begin{itemize}
    \item \textbf{Partition recovery.}
    We measure the variation of information (VI)
    \citep{WadeGhahramani2018} between the estimated and true
    partitions,
    $\mathrm{VI}_{\widehat{\xi}}
    =\mathrm{VI}(\widehat{\boldsymbol{\xi}},\boldsymbol{\xi}_0)$,
    and the posterior mean VI relative to the true partition,
    \begin{equation*}
    \overline{\mathrm{VI}}
    =\frac{1}{S}\sum_{s=1}^{S}
    \mathrm{VI}(\boldsymbol{\xi}^{(s)},\boldsymbol{\xi}_0),
    \end{equation*}
    where $\boldsymbol{\xi}_0$ denotes the true allocation vector.
    Additional measures include normalized mutual information
    (NMI) \citep{VinhEtAl2010,Gagolewski2025}, the adjusted Rand
    index (ARI) \citep{ChaconRastrojo2023}, and pairwise false
    discovery and false negative rates (FDR and FNR), all
    evaluated at the point partition estimate.

    \item \textbf{Number of occupied blocks.}
    We compare the posterior mean number of occupied blocks,
    \begin{equation*}
    K^*=\frac{1}{S}\sum_{s=1}^{S}K_n^{(s)},
    \end{equation*}
    with the true number of communities $K_0=5$.

    \item \textbf{Model fit and predictive assessment.}
    We consider the widely applicable information criterion
    (WAIC) \citep{VehtariEtAl2017}, the deviance information
    criterion (DIC) \citep{SpiegelhalterEtAl2014}, and the
    posterior predictive Brier score \citep{GneitingRaftery2007},
    evaluated over all $\binom{n}{2}$ observed dyads.
\end{itemize}

\subsection{Simulation results}

\begin{figure}[!htbp]
\centering
\includegraphics[width=\textwidth]
{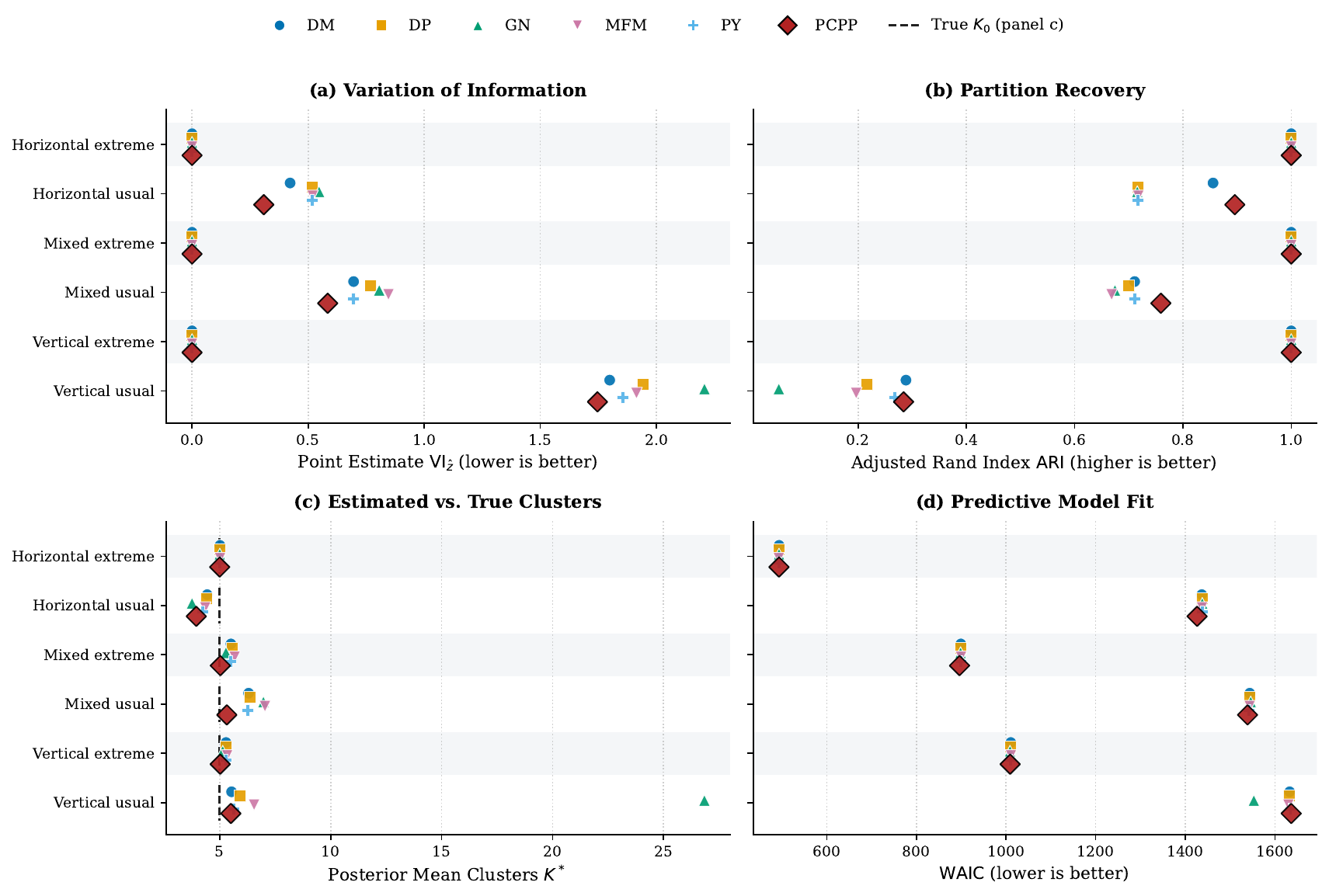}
\caption{Performance across simulation scenarios and partition
priors in terms of (a) variation of information of the point
partition estimate, (b) adjusted Rand index, (c) posterior mean
number of occupied blocks relative to the true value $K_0$
(vertical dashed lines), and (d) WAIC.}
\label{fig:sbm_36_runs_comparison}
\end{figure}

Table~\ref{tab:sbm_simulation_summary} and
Figure~\ref{fig:sbm_36_runs_comparison} summarize performance
across the simulation scenarios and partition priors.
Under strong separation, all priors recover the true partition
exactly at the point estimate. However, the PCPP achieves the
lowest posterior mean VI across all connectivity patterns,
tying with the GP in the Horizontal scenario at the reported
precision. Moreover, its posterior mean block count agrees with
the true number of communities, whereas competing priors tend
to overestimate it under Mixed and Vertical connectivity.
These results suggest that the PCPP provides effective
regularization against unnecessary block creation when the
community structure is well defined.

\begin{table}[!htbp]
\centering
\small
\setlength{\tabcolsep}{4.5pt}
\resizebox{\textwidth}{!}{%
\begin{tabular}{llcccccccccc}
\toprule
Scenario & Prior
& $\mathrm{VI}_{\widehat{\xi}}$
& $\overline{\mathrm{VI}}$
& $K^*$ & NMI & ARI & FDR & FNR & WAIC & DIC & Brier \\
\midrule
Horizontal extreme
& DM & \textbf{0.000} & 0.001 & 5.0 & \textbf{1.000}
& \textbf{1.000} & \textbf{0.000} & \textbf{0.000}
& 493.7 & 492.0 & \textbf{0.0463} \\
& DP & \textbf{0.000} & 0.001 & 5.0 & \textbf{1.000}
& \textbf{1.000} & \textbf{0.000} & \textbf{0.000}
& 493.7 & 492.0 & \textbf{0.0463} \\
& GP & \textbf{0.000} & \textbf{0.000} & 5.0 & \textbf{1.000}
& \textbf{1.000} & \textbf{0.000} & \textbf{0.000}
& 493.6 & 491.9 & \textbf{0.0463} \\
& MFM & \textbf{0.000} & 0.001 & 5.0 & \textbf{1.000}
& \textbf{1.000} & \textbf{0.000} & \textbf{0.000}
& \textbf{493.1} & \textbf{491.5} & \textbf{0.0463} \\
& PCPP & \textbf{0.000} & \textbf{0.000} & 5.0 & \textbf{1.000}
& \textbf{1.000} & \textbf{0.000} & \textbf{0.000}
& 493.5 & 491.9 & \textbf{0.0463} \\
& PYP & \textbf{0.000} & 0.001 & 5.0 & \textbf{1.000}
& \textbf{1.000} & \textbf{0.000} & \textbf{0.000}
& 493.7 & 492.0 & \textbf{0.0463} \\
\midrule
Horizontal usual
& DM & 0.422 & 0.679 & 4.4 & 0.857 & 0.856
& 0.166 & 0.050 & 1436.8 & 1357.3 & 0.1911 \\
& DP & 0.519 & 0.684 & 4.4 & 0.813 & 0.717
& 0.332 & \textbf{0.039} & 1438.0 & 1338.3 & 0.1917 \\
& GP & 0.547 & 0.656 & 3.8 & 0.801 & 0.716
& 0.334 & \textbf{0.039} & 1437.9 & \textbf{1335.5} & 0.1942 \\
& MFM & 0.519 & 0.690 & 4.3 & 0.813 & 0.717
& 0.332 & \textbf{0.039} & 1437.4 & 1340.7 & 0.1926 \\
& PCPP & \textbf{0.309} & \textbf{0.571} & 3.9
& \textbf{0.896} & \textbf{0.896} & \textbf{0.120}
& \textbf{0.039} & \textbf{1426.3} & 1350.1 & \textbf{0.1909} \\
& PYP & 0.519 & 0.677 & 4.2 & 0.813 & 0.717
& 0.332 & \textbf{0.039} & 1438.1 & 1343.4 & 0.1926 \\
\midrule
Mixed extreme
& DM & \textbf{0.000} & 0.038 & 5.5 & \textbf{1.000}
& \textbf{1.000} & \textbf{0.000} & \textbf{0.000}
& 899.3 & 890.3 & 0.1079 \\
& DP & \textbf{0.000} & 0.042 & 5.6 & \textbf{1.000}
& \textbf{1.000} & \textbf{0.000} & \textbf{0.000}
& 899.0 & 889.4 & 0.1078 \\
& GP & \textbf{0.000} & 0.023 & 5.3 & \textbf{1.000}
& \textbf{1.000} & \textbf{0.000} & \textbf{0.000}
& 898.7 & 892.5 & 0.1083 \\
& MFM & \textbf{0.000} & 0.050 & 5.7 & \textbf{1.000}
& \textbf{1.000} & \textbf{0.000} & \textbf{0.000}
& 899.8 & \textbf{888.5} & \textbf{0.1076} \\
& PCPP & \textbf{0.000} & \textbf{0.003} & 5.0
& \textbf{1.000} & \textbf{1.000} & \textbf{0.000}
& \textbf{0.000} & \textbf{896.3} & 894.8 & 0.1090 \\
& PYP & \textbf{0.000} & 0.038 & 5.5 & \textbf{1.000}
& \textbf{1.000} & \textbf{0.000} & \textbf{0.000}
& 898.9 & 890.1 & 0.1079 \\
\midrule
Mixed usual
& DM & 0.696 & 1.017 & 6.3 & 0.787 & 0.711
& 0.180 & \textbf{0.278} & 1543.8 & 1500.2 & 0.1941 \\
& DP & 0.769 & 1.025 & 6.4 & 0.767 & 0.700
& 0.176 & 0.297 & 1543.4 & 1504.6 & 0.1937 \\
& GP & 0.806 & 1.090 & 7.0 & 0.762 & 0.674
& 0.180 & 0.332 & 1546.1 & \textbf{1495.0} & \textbf{0.1904} \\
& MFM & 0.846 & 1.055 & 7.0 & 0.755 & 0.668
& 0.172 & 0.347 & 1543.7 & 1511.3 & 0.1917 \\
& PCPP & \textbf{0.584} & \textbf{0.943} & 5.3
& \textbf{0.827} & \textbf{0.759} & \textbf{0.092}
& \textbf{0.278} & \textbf{1539.0} & 1514.6 & 0.1936 \\
& PYP & 0.696 & 1.015 & 6.3 & 0.787 & 0.711
& 0.180 & \textbf{0.278} & 1542.3 & 1499.1 & 0.1942 \\
\midrule
Vertical extreme
& DM & \textbf{0.000} & 0.025 & 5.3 & \textbf{1.000}
& \textbf{1.000} & \textbf{0.000} & \textbf{0.000}
& 1010.7 & 1004.7 & 0.1252 \\
& DP & \textbf{0.000} & 0.025 & 5.3 & \textbf{1.000}
& \textbf{1.000} & \textbf{0.000} & \textbf{0.000}
& 1010.2 & 1004.5 & 0.1252 \\
& GP & \textbf{0.000} & 0.015 & 5.1 & \textbf{1.000}
& \textbf{1.000} & \textbf{0.000} & \textbf{0.000}
& \textbf{1009.0} & 1005.3 & 0.1255 \\
& MFM & \textbf{0.000} & 0.029 & 5.3 & \textbf{1.000}
& \textbf{1.000} & \textbf{0.000} & \textbf{0.000}
& 1010.9 & \textbf{1004.0} & \textbf{0.1251} \\
& PCPP & \textbf{0.000} & \textbf{0.007} & 5.0
& \textbf{1.000} & \textbf{1.000} & \textbf{0.000}
& \textbf{0.000} & 1009.2 & 1006.9 & 0.1257 \\
& PYP & \textbf{0.000} & 0.024 & 5.3 & \textbf{1.000}
& \textbf{1.000} & \textbf{0.000} & \textbf{0.000}
& 1010.3 & 1004.5 & 0.1252 \\
\midrule
Vertical usual
& DM & 1.799 & \textbf{1.862} & 5.5 & 0.423
& \textbf{0.288} & 0.574 & \textbf{0.533}
& 1632.8 & 1540.8 & 0.2180 \\
& DP & 1.943 & 1.892 & 5.9 & 0.413 & 0.216
& 0.610 & 0.637 & 1631.4 & 1529.7 & 0.2171 \\
& GP & 2.207 & 2.242 & 26.8 & \textbf{0.562} & 0.053
& \textbf{0.389} & 0.958 & \textbf{1552.9}
& \textbf{1450.6} & \textbf{0.1453} \\
& MFM & 1.914 & 1.944 & 6.6 & 0.442 & 0.196
& 0.611 & 0.683 & 1630.2 & 1520.0 & 0.2146 \\
& PCPP & \textbf{1.746} & 1.953 & 5.5 & 0.523 & 0.284
& 0.478 & 0.676 & 1636.4 & 1535.4 & 0.2124 \\
& PYP & 1.854 & 1.892 & 5.6 & 0.417 & 0.267
& 0.585 & 0.560 & 1634.9 & 1542.6 & 0.2175 \\
\bottomrule
\end{tabular}%
}
\caption{Performance of Bayesian SBMs across partition priors
and simulation scenarios. Lower values are preferable for
$\mathrm{VI}_{\widehat{\xi}}$, $\overline{\mathrm{VI}}$,
FDR, FNR, WAIC, DIC, and Brier, whereas higher values are
preferable for NMI and ARI. The posterior mean number of occupied
blocks $K^*$ is compared with the true value $K_0=5$.
Boldface indicates the best reported performance within each
scenario and criterion, excluding $K^*$.}
\label{tab:sbm_simulation_summary}
\end{table}

Under moderate separation, the influence of the partition prior
becomes more pronounced. The PCPP achieves the best or tied-best
performance across all partition recovery metrics in the
Horizontal and Mixed scenarios, together with the lowest WAIC.
It also attains the lowest Brier score under Horizontal
connectivity, although the posterior mean block count
underestimates the true value. Under Mixed connectivity,
the PCPP exhibits the least overestimation of the number
of communities, whereas the GP and MFM favor more fragmented
partitions. Nevertheless, the GP achieves lower DIC and Brier
scores, highlighting differences between structural recovery
and model-fit criteria.

The Vertical scenario under moderate separation poses the
greatest challenge, with poor partition recovery across all
priors. The GP exhibits substantial overpartitioning, reflected
in its high posterior mean block count, poor VI and ARI,
and high FNR. This behavior is consistent with the quadratic
reinforcement of new-block creation through the factor
$k(k-\gamma)$ in its predictive distribution when the likelihood
provides limited evidence about community structure.
Despite achieving the lowest WAIC, DIC, and Brier score,
as well as favorable NMI and FDR, the GP fails to recover the
underlying community structure. In contrast, the PCPP
maintains a posterior mean block count close to the true value
and achieves the lowest point-estimate VI, whereas the DM
provides better posterior mean VI and ARI.

Overall, the PCPP provides competitive partition recovery and
block-count estimation, particularly under moderate separation.
Its finite random capacity offers a mechanism for controlling
block proliferation while accommodating heterogeneous block
sizes. The results also highlight the distinction between
recovering latent structure and achieving favorable model-fit
criteria. Although no prior uniformly dominates, the PCPP
offers a favorable balance between structural recovery and
model complexity across the configurations considered.
These findings remain conditional on the simulated networks
and prior calibration.

\section{Application: Colombian political network}
\label{sec:colombian-politics}

We apply the Bayesian SBM under the proposed PCPP prior to a
network of Colombian political figures and compare the inferred
community structure with those obtained under the DP, PYP, DM,
GP, and MFM priors.

\subsection{Network construction and inference setup}
\label{subsec:politics-network-description}

The dataset comprises $264$ individuals, $50$ binary indicators
of political offices held, and individual-level personal,
educational, and political attributes.
We construct a bipartite graph
$\mathcal{B}=(V_P\cup V_C,E_B)$ linking $|V_P|=264$ individuals
to $|V_C|=50$ political offices through $|E_B|=379$ edges.
Projecting $\mathcal{B}$ onto $V_P$ yields a simple, undirected,
binary network $G=(V,E)$, in which two individuals are connected
if they have held at least one common political office.

\begin{figure}[!htbp]
\centering
\includegraphics[width=0.95\textwidth]
{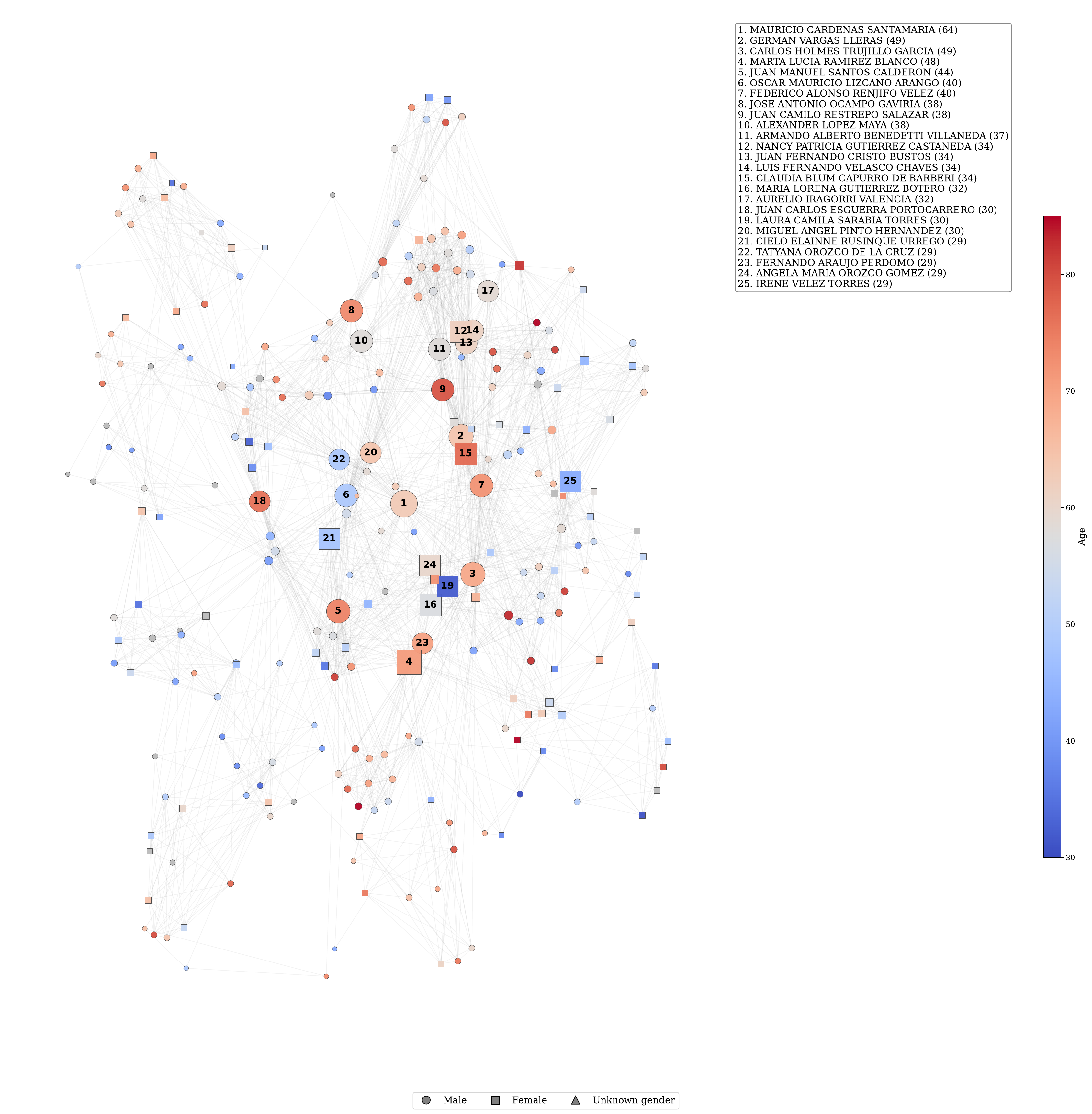}
\caption{Projected network of Colombian political figures
($n=264$, $m=2014$). Node attributes are displayed for
descriptive purposes and excluded from the SBM likelihood.}
\label{fig:politics-network}
\end{figure}

Table~\ref{tab:politics-network-summary} summarizes the resulting
network, which consists of a single connected component with
low density, high local clustering, and relatively short
average path lengths.
Individual attributes, including age, gender, political party,
education, and presidential administration, are excluded from
the SBM likelihood and used exclusively for descriptive
visualization (Figure~\ref{fig:politics-network}) and post-hoc
assessment of the inferred communities.
Thus, community estimation relies entirely on network topology.

\begin{table}[!htbp]
\centering
\small
\caption{Descriptive characteristics of the Colombian political
network.}
\label{tab:politics-network-summary}
\begin{tabular}{lc@{\qquad}lc}
\toprule
Characteristic & Value & Characteristic & Value \\
\midrule
Individuals ($n$) & 264
& Standard deviation of degree & 9.1132 \\
Political offices & 50
& Average clustering coefficient & 0.8792 \\
Bipartite edges & 379
& Connected components (isolated nodes) & 1 (0) \\
Projected edges ($m$) & 2014
& Largest component size & 264 \\
Network density & 0.0580
& Average shortest path length & 3.0234 \\
Average degree & 15.2576 & & \\
\bottomrule
\end{tabular}
\end{table}

Repeated applications of the Louvain algorithm with different
random seeds typically yielded partitions with approximately
ten communities. Accordingly, we adopt a data-informed
calibration targeting $\textsf{E}[K_{264}]=10$ across partition
priors, fixing $\sigma=0.01$ for the PYP, $K=30$ for the DM,
$p_K(m)=1/30$ for $m=1,\ldots,30$ for the MFM, $\gamma=0.60$
for the GP, and $\omega=0.5$ for the PCPP.

All models assign independent $\textsf{Beta}(1,1)$ priors to
the block connection probabilities and are initialized at a
common Louvain partition comprising $13$ communities of sizes
$(39,15,28,11,34,40,14,12,31,16,10,7,7)$.
Posterior inference employs the hybrid Gibbs and split--merge
sampler described in Appendix~\ref{app:SBMs}, with Gibbs
selection probability $p_G=0.125$.
Each chain is run for $25{,}000$ iterations, discarding the
first $5{,}000$ as burn-in and retaining $S=5{,}000$ draws
through thinning at intervals of four iterations.
For each prior, the point partition estimate
$\widehat{\boldsymbol{\xi}}$ is obtained by minimizing posterior
expected Binder loss using the corresponding $264\times264$
posterior similarity matrix, as in the simulation study.
Inference under the PCPP employs its Dirichlet approximation.

\subsection{Posterior summaries and predictive performance}
\label{subsec:politics-posterior-results}

Table~\ref{tab:politics-posterior-summary} summarizes posterior
inference and predictive assessment across partition priors.
All specifications identify finer community structures than
the Louvain initialization, with DP and MFM yielding identical
block counts, followed by PYP, DM, and GP.
The PCPP produces the most parsimonious point partition in
terms of the number of occupied blocks.

Posterior partitions under the competing priors remain highly
concentrated around their respective point estimates, whereas
the PCPP exhibits greater posterior dispersion, as reflected
in its higher mean VI, lower mean ARI, and greater variability
in the number of occupied blocks.
These differences indicate greater estimated uncertainty
about community membership under the PCPP.

\begin{table}[!htbp]
\centering
\small
\caption{Posterior and predictive summaries for the Colombian political
network based on $S=5{,}000$ MCMC draws. $\widehat{K}$ and $K^*$
denote the estimated and posterior mean block counts, respectively.
SD and CrI denote posterior standard deviation and $95\%$ credible
interval. $\overline{\mathrm{VI}}_{\widehat{\xi}}$ and
$\overline{\mathrm{ARI}}_{\widehat{\xi}}$ quantify posterior agreement
with the Binder estimate. LL and LP denote the collapsed
log-likelihood and unnormalized log-posterior, respectively.
Predictive summaries include WAIC, lppd, $p_{\mathrm{WAIC}}$,
and Brier score. Boldface indicates the most favorable values
for selected criteria.}
\setlength{\tabcolsep}{3.8pt}
\resizebox{\textwidth}{!}{%
\begin{tabular}{lccccccccccccc}
\toprule
Prior
& $\widehat{K}$
& $K^*$ (SD)
& $95\%$ CrI
& $\overline{\mathrm{VI}}_{\widehat{\xi}}$
& $\overline{\mathrm{ARI}}_{\widehat{\xi}}$
& $\mathrm{LL}_{\mathrm{med}}$
& $\mathrm{LL}_{\mathrm{mean}}$
& $\mathrm{LP}_{\mathrm{med}}$
& $\mathrm{LP}_{\mathrm{mean}}$
& WAIC
& lppd
& $p_{\mathrm{WAIC}}$
& Brier \\
\midrule
DP
& 26 & 25.12 (0.33) & $[25,26]$
& 0.055 & 0.977
& $-3178.17$ & $-3178.75$
& $-3955.97$ & $-3956.56$
& 4738.69 & $-2198.23$ & 171.11 & 0.1236 \\
PYP
& 25 & 25.01 (0.29) & $[24,26]$
& \textbf{0.048} & \textbf{0.980}
& $-3168.65$ & $-3168.77$
& $-3944.23$ & $-3944.84$
& \textbf{4738.46} & $-2207.03$
& 162.19 & 0.1207 \\
DM
& 25 & 24.87 (0.38) & $[24,25]$
& 0.050 & \textbf{0.980}
& $-3168.65$ & $-3169.28$
& $-3946.09$ & $-3946.71$
& 4760.51 & $-2210.77$ & 169.48 & 0.1207 \\
GP
& 25 & 25.04 (0.28) & $[25,26]$
& 0.051 & \textbf{0.980}
& $-3168.51$ & $\boldsymbol{-3168.55}$
& $-3927.61$ & $-3928.27$
& 4738.96 & $-2201.47$ & 168.01 & \textbf{0.1206} \\
MFM
& 26 & 25.09 (0.30) & $[25,26]$
& 0.055 & 0.977
& $-3178.11$ & $-3178.66$
& $-3949.46$ & $-3950.01$
& 4740.35 & $-2199.85$ & 170.33 & 0.1237 \\
PCPP
& 24 & 24.01 (0.46) & $[23,25]$
& 0.120 & 0.952
& $\boldsymbol{-3165.82}$ & $-3179.41$
& $-3956.09$ & $-3969.06$
& 4932.93 & $\boldsymbol{-2172.80}$
& 293.67 & 0.1228 \\
\bottomrule
\end{tabular}%
}
\label{tab:politics-posterior-summary}
\end{table}

The PCPP achieves the highest median collapsed log-likelihood
and upper endpoint of its $95\%$ posterior interval
($-3161.48$ versus $-3170.93$ to $-3165.92$ under the competing
priors).
However, its lower mean log-likelihood reflects substantial
posterior variability (SD $=19.82$, with a $95\%$ posterior
interval of $[-3210.11,-3161.48]$), including configurations
with considerably lower likelihood.

Although the PCPP achieves the highest lppd, its larger
effective complexity penalty $p_{\mathrm{WAIC}}$ results
in the highest WAIC.
Thus, the smaller number of occupied blocks does not translate
into lower effective model complexity.
The reported posterior predictive Brier scores, evaluated over
all $\binom{264}{2}=34{,}716$ observed dyads, are similar across
partition priors.
Overall, the PCPP favors a more parsimonious community structure
while exhibiting greater posterior variability and less favorable
WAIC than the competing specifications.

\subsection{Comparison of inferred community structures and external assessment}
\label{subsec:politics-community-comparison}

\begin{figure}[!b]
\centering
\includegraphics[width=\textwidth]
{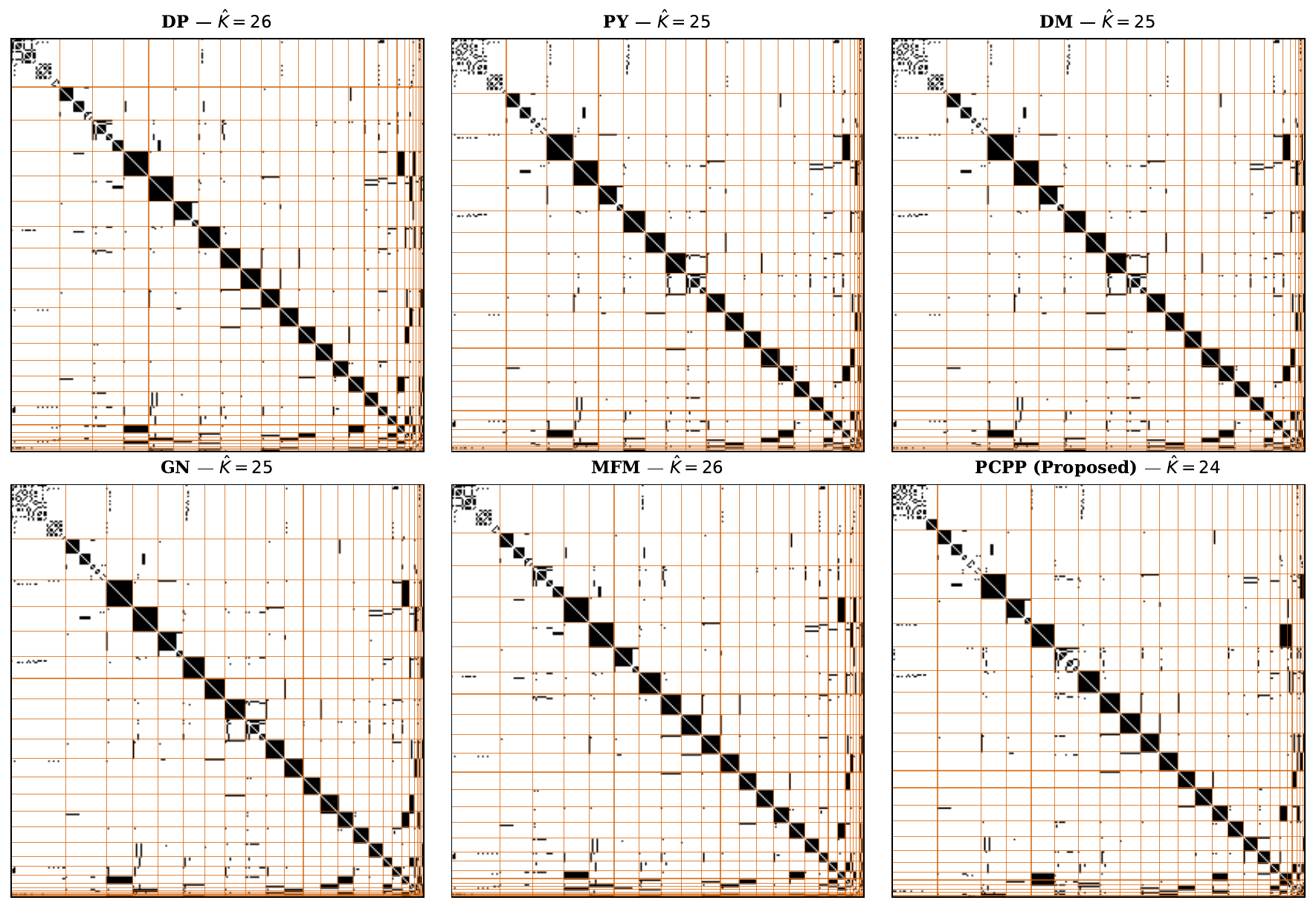}
\caption{Adjacency matrices of the Colombian political network
reordered according to the Binder point partition estimates
under the six priors, with blocks ordered by decreasing size.
Solid lines indicate block boundaries, and $\widehat{K}$
denotes the estimated number of communities.}
\label{fig:politics-adjacency}
\end{figure}

\begin{figure}[!htbp]
\centering
\includegraphics[width=\textwidth]
{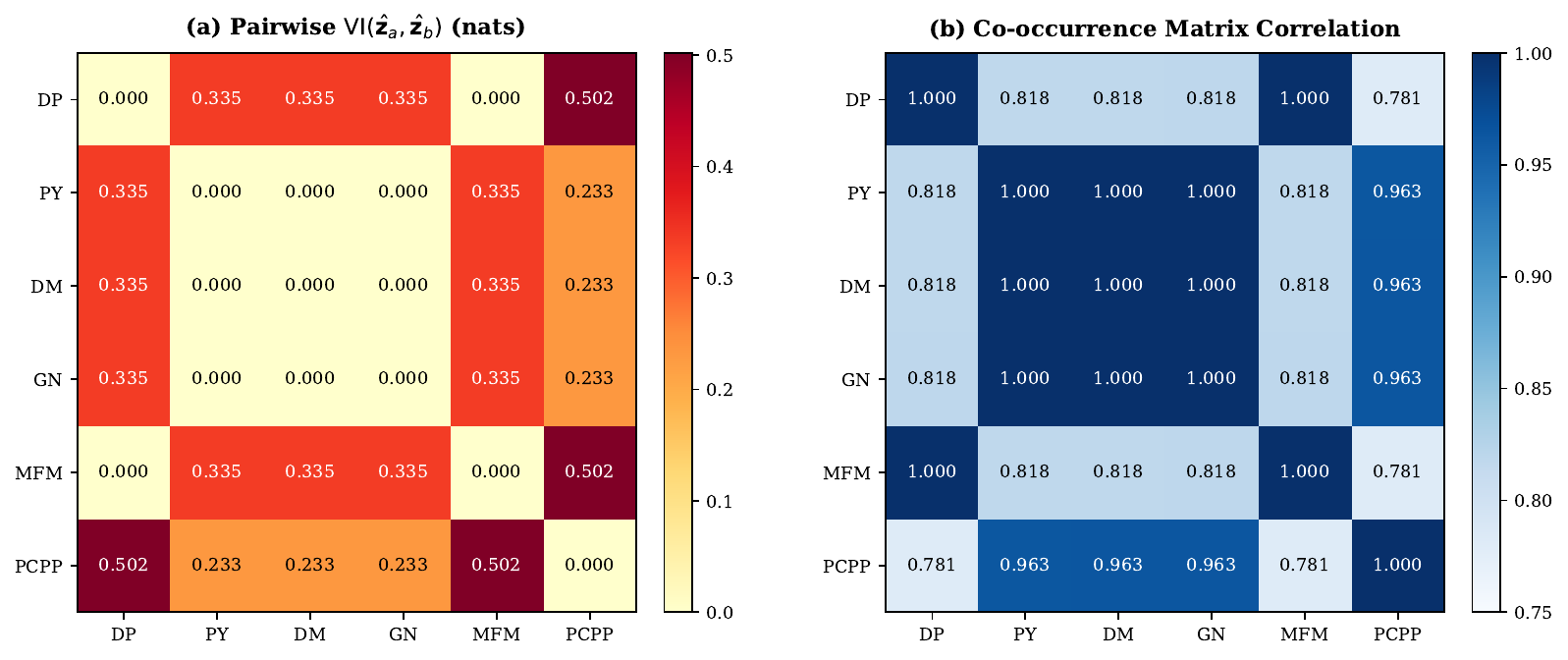}
\caption{Cross-prior comparison of inferred community
structures in terms of (a) pairwise VI between Binder point
partition estimates and (b) Pearson correlations between
posterior similarity matrices.}
\label{fig:politics-cross-prior}
\end{figure}

Figures~\ref{fig:politics-adjacency}
and~\ref{fig:politics-cross-prior} compare the Binder point
estimates and posterior similarity matrices across priors.
Two consensus groups emerge among the benchmark specifications.
The DP and MFM yield identical point partitions
($\mathrm{VI}=0$, $\mathrm{ARI}=1$) and virtually identical
posterior similarity matrices ($r=1.000$ at the reported
precision).
Similarly, the PYP, DM, and GP yield identical point partitions
and nearly identical posterior similarity matrices
($r\geq0.9998$).
Agreement between the two consensus groups remains substantial
($\mathrm{VI}=0.335$, $\mathrm{ARI}=0.812$,
$\mathrm{NMI}=0.944$, $r=0.818$).

\begin{figure}[!b]
\centering
\includegraphics[width=\textwidth]
{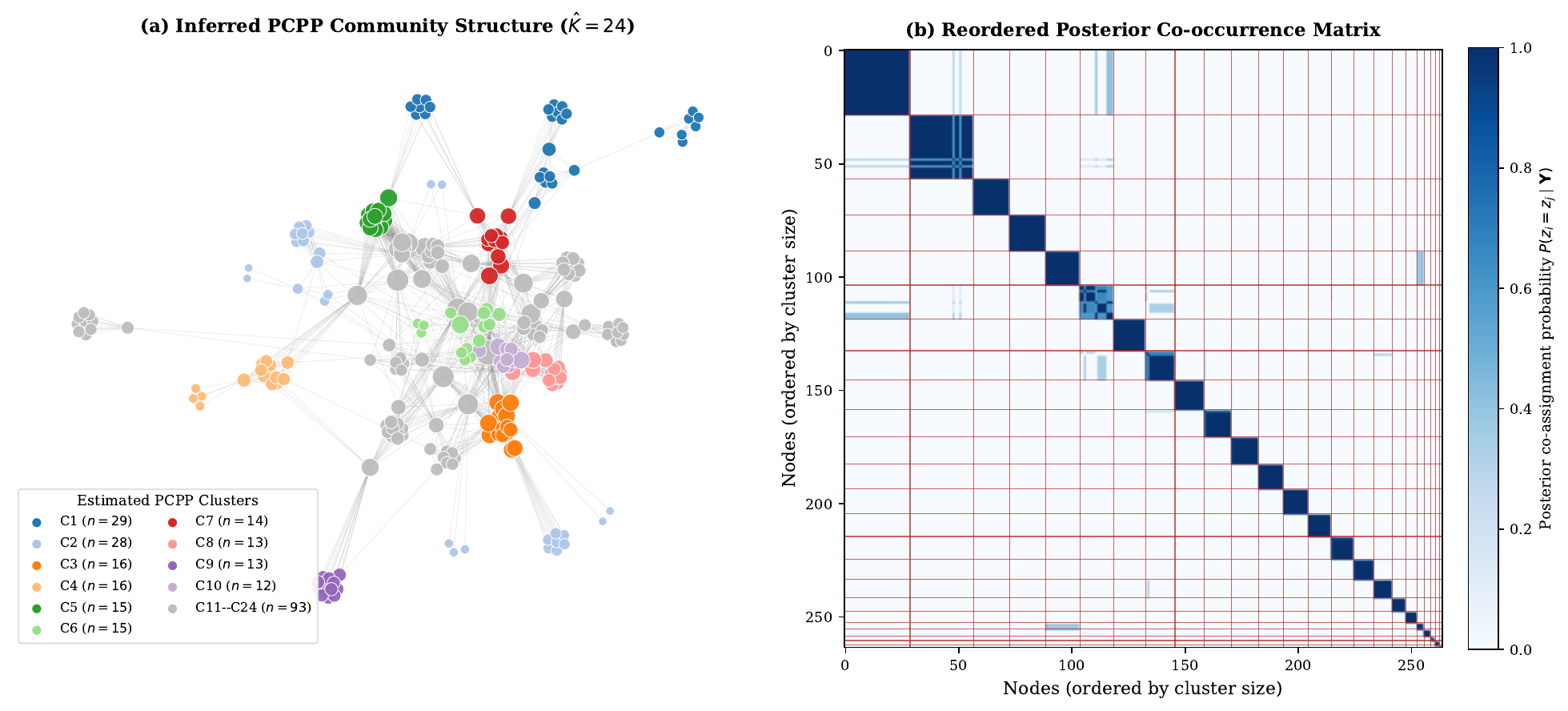}
\caption{Community structure inferred under the PCPP.
Panel (a) displays the projected network with nodes colored
according to the Binder point partition estimate
$\widehat{\boldsymbol{\xi}}_{\textsf{PCPP}}$ and sized
proportionally to their degrees.
Panel (b) displays the corresponding posterior similarity
matrix, with communities ordered by decreasing size.}
\label{fig:politics-pcpp-communities}
\end{figure}

The PCPP produces a distinct, slightly coarser partition that
agrees more closely with the PYP, DM, and GP consensus
($\mathrm{VI}=0.233$, $\mathrm{ARI}=0.898$,
$\mathrm{NMI}=0.961$, $r=0.963$)
than with the DP and MFM consensus
($\mathrm{VI}=0.502$, $\mathrm{ARI}=0.736$,
$\mathrm{NMI}=0.916$, $r=0.781$).
These results suggest that the PCPP consolidates some of the
smaller blocks identified by the competing priors, although
the resulting partitions need not be nested.

Figure~\ref{fig:politics-pcpp-communities} displays the
$24$ communities inferred under the PCPP and the corresponding
posterior similarity matrix.
The largest communities, $\mathrm{C1}$ and $\mathrm{C2}$,
comprise $29$ and $28$ individuals, respectively, whereas
$\mathrm{C12}$ comprises $11$ individuals and the remaining
twelve smaller communities contain $93$ individuals altogether.
The posterior similarity matrix exhibits a pronounced
block-diagonal structure, with membership uncertainty
concentrated among relatively few individuals.

\begin{figure}[!htbp]
\centering
\includegraphics[width=\textwidth]
{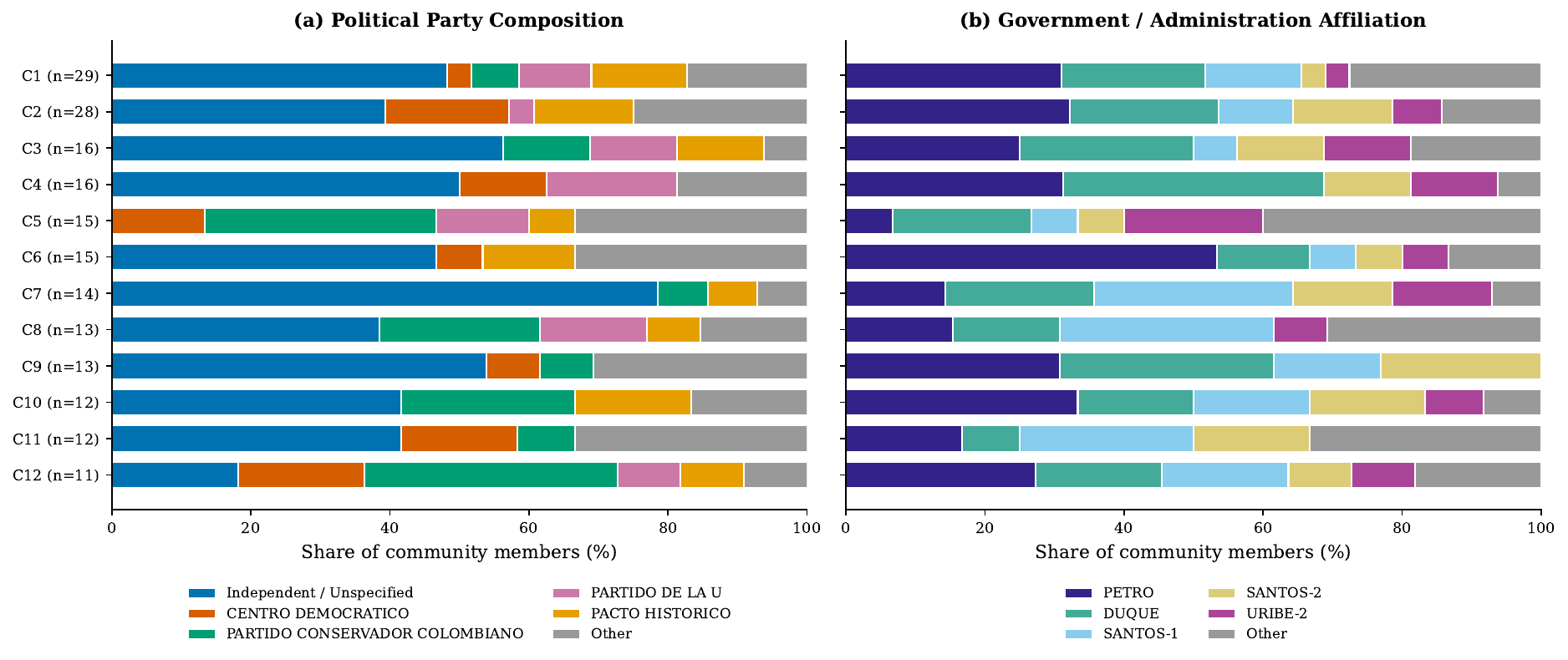}
\caption{External characterization of the twelve largest
communities inferred under the PCPP in terms of
(a) political party composition and (b) presidential
administration affiliation.
Neither attribute is included in the SBM likelihood.}
\label{fig:politics-attributes}
\end{figure}

To assess the substantive relevance of the inferred communities,
Figure~\ref{fig:politics-attributes} examines the political
composition of the twelve largest PCPP communities using
attributes excluded from model fitting.
Several communities exhibit pronounced concentrations by
political party, including the \textit{Partido Conservador
Colombiano} in $\mathrm{C5}$ and $\mathrm{C12}$,
\textit{Centro Democrático} in $\mathrm{C2}$, and the
\textit{Partido de la U} in $\mathrm{C4}$.
Similar patterns emerge across presidential administrations,
including officials associated with Petro in $\mathrm{C6}$,
Duque in $\mathrm{C4}$, and the first Santos administration
in $\mathrm{C7}$ and $\mathrm{C8}$.

These associations provide descriptive evidence that communities
inferred exclusively from shared political offices capture
meaningful institutional and political affiliations.

Overall, the PCPP identifies a comparatively parsimonious and
substantively interpretable community structure while allowing
greater posterior uncertainty about individual memberships.
Although it does not achieve the lowest WAIC, its inferred
partition exhibits substantial agreement with competing
specifications and meaningful associations with external
political attributes.
The application therefore illustrates the role of the
partition prior in balancing structural regularization,
posterior uncertainty, and predictive performance.

\section{Discussion}\label{sec:discussion}

This paper introduces the Pairwise Competition Partition Process
(PCPP), a Bayesian random partition prior that combines a shifted
Poisson distribution for the number of potential groups with a random
tournament mechanism that induces heterogeneity in allocation weights.
Within the general framework of exchangeable random partitions
\citep{kingman1978representation,pitman2006combinatorial,GnedinPitman2006},
we establish exchangeability, projective consistency, full support,
an exact exchangeable partition probability function (EPPF),
almost-sure saturation at a finite random number of blocks, and
an explicit characterization of Herfindahl--Hirschman concentration.
Unlike conventional finite-capacity partition priors
\citep{Gnedin2010,MillerHarrison2018},
the PCPP explicitly separates group capacity, regulated by $\theta$,
from competition-induced weight dispersion, controlled by $\omega$.
To circumvent the computational cost of evaluating joint tournament
moments, we derive a symmetric Dirichlet approximation with
concentration parameter $\alpha_m=m/\omega^2-1/m$ for $m\geq2$
and $\omega>0$. This approximation preserves the first two
conditional moments and expected concentration of the exact PCPP
while facilitating posterior inference through a hybrid MCMC sampler
combining collapsed Gibbs and split--merge updates
\citep{Neal2000,JainNeal2004}.

The simulation study illustrates the competitive performance of
the PCPP within Bayesian SBMs
\citep{GengEtAl2019,LegramantiEtAl2022}
under assortative, disassortative, and mixed connectivity patterns.
Under strong separation, the PCPP recovers the true partition with
minimal posterior expected discrepancy and accurate block-count
estimation. Under moderate separation, it achieves favorable
partition recovery and WAIC in the assortative and mixed scenarios,
while mitigating the substantial block proliferation exhibited by
the GP under weak disassortative structure. In the Colombian
political network ($n=264$), the PCPP identifies a comparatively
parsimonious partition with $\widehat{K}=24$ blocks, achieving the
highest median collapsed log-likelihood and log pointwise predictive
density, although its larger effective complexity penalty results
in a less favorable WAIC. This distinction highlights that
structural parsimony does not necessarily imply lower predictive
complexity \citep{VehtariEtAl2017}.
The inferred partition exhibits substantial agreement with
competing priors and meaningful associations with political
parties and presidential administrations, despite excluding
individual attributes from the likelihood.
Overall, these findings illustrate the potential of the PCPP to
balance structural regularization, community recovery, and posterior
uncertainty \citep{WadeGhahramani2018}, without uniformly dominating
competing priors across all evaluation criteria. Nevertheless,
further empirical assessment across network sizes, connectivity
patterns, independent replicates, and hyperparameter configurations
is warranted.

Several directions remain open for future research.
First, assigning joint hyperpriors to $(\theta,\omega)$ would replace
fixed calibration with data-driven inference on group capacity
and weight heterogeneity, extending hierarchical approaches
to finite-mixture modeling \citep{FruhwirthSchnatterEtAl2021}
and motivating further investigation of finite-sample
identifiability and posterior concentration.
Second, extending fair Bernoulli competitions to Bradley--Terry--Luce
or covariate-dependent tournament models
\citep{BradleyTerry1952,Hunter2004} would provide a mechanism for
incorporating external information into group allocation weights
while motivating an assessment of the resulting exchangeability
properties. Third, embedding the PCPP within degree-corrected
\citep{KarrerNewman2011}, weighted \citep{AicherEtAl2015},
multilayer \citep{Peixoto2015}, and dynamic SBMs
\citep{MatiasMiele2017} would broaden its applicability to more
complex relational structures. Finally, developing variational
inference \citep{BleiEtAl2017} and sequential Monte Carlo methods
\citep{DelMoralEtAl2006}, together with further theoretical and
numerical assessment of the Dirichlet approximation, would
facilitate inference in large-scale and time-evolving networks.

\section*{Statements and declarations}

The authors declare that they have no financial interests or personal relationships that could influence the work described in this article.

During the preparation of this paper, the authors used ChatGPT-5 to improve the language and readability. After using this tool, the authors reviewed and edited the content as necessary and assume full responsibility for the content of the publication.

The code and data used in this study are available in the GitHub repository:
\href{https://github.com/cnosa/PCPPforBSSBM/}{github.com/ cnosa/PCPPforBSSBM/}.

\bibliographystyle{apalike}
\bibliography{references}

\appendix

\section{Gibbs-Type Partition Priors}
\label{app:priors}

A random partition $\boldsymbol{\Pi}_n$ of $[n]$ can be represented
by an allocation vector $\boldsymbol{\xi}=(\xi_1,\ldots,\xi_n)^\top$,
where $\xi_i$ denotes the group membership of individual $i$.
The induced partition
$\boldsymbol{\Pi}_n=\{\{i\in[n]:\xi_i=j\}:j\geq1\}
\setminus\{\emptyset\}$ is invariant under permutations of group
labels. Given random allocation probabilities
$\boldsymbol{\pi}=(\pi_j)_{j\geq1}$, with $\pi_j\geq0$ and
$\sum_{j\geq1}\pi_j=1$, the conditionally iid sequence
$\xi_i\mid\boldsymbol{\pi}\sim_{\mathrm{iid}}
\textsf{Categorical}(\boldsymbol{\pi})$, $i\geq1$, induces an
exchangeable and projectively consistent family of random
partitions $(\boldsymbol{\Pi}_n)_{n\geq1}$.
Finite-dimensional allocation probability vectors are accommodated
by setting $\pi_j=0$ beyond their support.

Let $K_n=|\boldsymbol{\Pi}_n|$ denote the number of occupied blocks
and consider a realization $\pi=\{B_1,\ldots,B_k\}$, where the
occupied blocks are enumerated arbitrarily and have sizes
$n_j=|B_j|$ satisfying $\sum_{j=1}^{k}n_j=n$.
Define
$p_j=p(B_j\cup\{n+1\}\in\boldsymbol{\Pi}_{n+1}
\mid\boldsymbol{\Pi}_n=\pi)$ and
$p_{\mathrm{new}}=p(\{n+1\}\in\boldsymbol{\Pi}_{n+1}
\mid\boldsymbol{\Pi}_n=\pi)$
as the predictive probabilities of joining an existing block
$B_j$ and creating a new singleton block, respectively.
For Gibbs-type partitions with $V_{n,k}>0$, ratios of consecutive
EPPFs yield
\begin{equation*}
p_j=(n_j-\sigma)\frac{V_{n+1,k}}{V_{n,k}}
\quad\text{and}\quad
p_{\mathrm{new}}=\frac{V_{n+1,k+1}}{V_{n,k}}.
\end{equation*}
The backward recursion
$V_{n,k}=(n-\sigma k)V_{n+1,k}+V_{n+1,k+1}$
ensures that $\sum_{j=1}^{k}p_j+p_{\mathrm{new}}=1$.
The priors presented below correspond to different specifications
of the discount parameter $\sigma$ and the coefficients $(V_{n,k})$.
Throughout, $(a)_r=a(a+1)\cdots(a+r-1)$ and
$a_{(r)}=a(a-1)\cdots(a-r+1)$ denote the rising and falling
factorials, respectively, with $(a)_0=a_{(0)}=1$.
Empty products are equal to one.

\subsection{Dirichlet--multinomial}

The Dirichlet--multinomial (DM) prior assumes a fixed number $K$
of potential groups with allocation probabilities
$\boldsymbol{\pi}=(\pi_1,\ldots,\pi_K)^\top\in\Delta^{K-1}$, where
$\Delta^{K-1}=\{\boldsymbol{\pi}\in[0,1]^K:
\sum_{j=1}^{K}\pi_j=1\}$.
Under the symmetric prior
$\boldsymbol{\pi}\sim\textsf{Dirichlet}(\rho,\ldots,\rho)$,
with $\rho>0$, each weight satisfies $\textsf{E}[\pi_j]=1/K$.
Smaller values of $\rho$ favor heterogeneous weights, whereas
larger values concentrate them around uniformity.
The allocation mechanism described above yields group counts
$N_j=\sum_{i=1}^{n}\mathbb{I}(\xi_i=j)$, $j=1,\ldots,K$,
with $\sum_{j=1}^{K}N_j=n$ and conditional distribution
\begin{equation*}
p(N_1=c_1,\ldots,N_K=c_K\mid\boldsymbol{\pi})
=\frac{n!}{\prod_{j=1}^{K}c_j!}
\prod_{j=1}^{K}\pi_j^{c_j},
\end{equation*}
for nonnegative integers $c_1,\ldots,c_K$ satisfying
$\sum_{j=1}^{K}c_j=n$.
Marginalizing over $\boldsymbol{\pi}$ yields the
Dirichlet--multinomial distribution \citep{Mosimann1962}
\begin{align*}
p(N_1=c_1,\ldots,N_K=c_K)
&=\int_{\Delta^{K-1}}
p(N_1=c_1,\ldots,N_K=c_K\mid\boldsymbol{\pi})
p(\boldsymbol{\pi})\,\textsf{d}\boldsymbol{\pi}\\
&=\frac{n!}{\prod_{j=1}^{K}c_j!}
\frac{\Gamma(K\rho)}{\Gamma(n+K\rho)}
\prod_{j=1}^{K}\frac{\Gamma(c_j+\rho)}{\Gamma(\rho)}.
\end{align*}
Integrating the probability of a particular allocation and
accounting for the $K_{(k)}=K!/(K-k)!$ distinct assignments of
$k$ occupied blocks to $K$ group labels yields the EPPF
\begin{equation*}
p_{\textsf{DM}}(n_1,\ldots,n_k)
=K_{(k)}
\frac{\Gamma(K\rho)}{\Gamma(n+K\rho)}
\prod_{j=1}^{k}\frac{\Gamma(n_j+\rho)}{\Gamma(\rho)},
\qquad k\leq K,
\end{equation*}
and zero otherwise. Since
$\Gamma(n_j+\rho)/\Gamma(\rho)
=\rho(1+\rho)_{n_j-1}$,
the DM belongs to the Gibbs-type family with $\sigma=-\rho$ and
coefficients
\begin{equation*}
V_{n,k}=\frac{K_{(k)}\rho^k}{(K\rho)_n},
\qquad k\leq K,
\end{equation*}
and $V_{n,k}=0$ otherwise.
By conjugacy,
$\boldsymbol{\pi}\mid\boldsymbol{\xi}
\sim\textsf{Dirichlet}(N_1+\rho,\ldots,N_K+\rho)$,
yielding the predictive probabilities
\begin{equation*}
p_j=\frac{n_j+\rho}{n+K\rho}
\quad\text{and}\quad
p_{\mathrm{new}}=\frac{\rho(K-k)}{n+K\rho}.
\end{equation*}
Thus, existing blocks receive predictive weight $n_j+\rho$,
whereas, for fixed $n$, the probability of creating a new block
decreases with $k$ and vanishes at $k=K$.
Since all allocation weights are almost surely positive,
$K_n\leq K$ for every $n$ and $K_n\to K$ almost surely as
$n\to\infty$.
For fixed $n$, letting $K\to\infty$ with total concentration
$K\rho=\theta$ held fixed recovers the partition distribution
induced by the Dirichlet process.

\subsection{Dirichlet process}

The Dirichlet process (DP) partition prior arises as the limiting
case of the DM prior with $\rho=\theta/K$, $\theta>0$, as
$K\to\infty$ for fixed $n$.
Under this specification, the predictive probabilities converge
to those of the Chinese restaurant process (CRP)
\citep{BlackwellMacQueen1973,pitman2006combinatorial}
\begin{equation*}
p_j=\frac{n_j}{n+\theta}
\quad\text{and}\quad
p_{\mathrm{new}}=\frac{\theta}{n+\theta},
\end{equation*}
thereby removing any fixed upper bound on the number of blocks
across sample sizes.

More generally, the DP defines a random probability measure
$G\sim\textsf{DP}(\theta,H)$ on a standard Borel space
$(\mathcal{X},\mathcal{A})$, with base probability measure $H$,
such that
\begin{equation*}
(G(A_1),\ldots,G(A_m))
\sim\textsf{Dirichlet}(\theta H(A_1),\ldots,\theta H(A_m))
\end{equation*}
for every finite measurable partition $\{A_1,\ldots,A_m\}$ of
$\mathcal{X}$, where components with $H(A_j)=0$ satisfy
$G(A_j)=0$ almost surely and are omitted from the Dirichlet
distribution \citep{Ferguson1973}.
For every $A\in\mathcal{A}$,
\begin{equation*}
\textsf{E}[G(A)]=H(A)
\quad\text{and}\quad
\textsf{Var}[G(A)]=\frac{H(A)(1-H(A))}{\theta+1},
\end{equation*}
so $\theta$ regulates the concentration of $G$ around $H$.
Since $G$ is almost surely discrete, ties among
$X_i\mid G\sim_{\mathrm{iid}}G$, $i\geq1$, induce a random
partition. The corresponding predictive distribution is
\begin{equation*}
p(X_{n+1}\in\cdot\mid X_1,\ldots,X_n)
=\frac{\theta}{n+\theta}H(\cdot)
+\frac{1}{n+\theta}\sum_{i=1}^{n}\delta_{X_i}(\cdot),
\end{equation*}
where $\delta_{X_i}$ denotes the Dirac measure at $X_i$
\citep{BlackwellMacQueen1973}.
For non-atomic $H$, this distribution recovers the CRP
predictive probabilities, whose sequential product yields the EPPF
\begin{equation*}
p_{\textsf{DP}}(n_1,\ldots,n_k)
=\frac{\theta^k}{(\theta)_n}\prod_{j=1}^{k}(n_j-1)!
=\frac{\theta^k\Gamma(\theta)}{\Gamma(n+\theta)}
\prod_{j=1}^{k}\Gamma(n_j).
\end{equation*}
Thus, the DP belongs to the Gibbs-type family with $\sigma=0$
and coefficients
\begin{equation*}
V_{n,k}=\frac{\theta^k}{(\theta)_n}.
\end{equation*}
Unlike the DM, the number of occupied blocks exhibits unbounded
logarithmic growth, with
\begin{equation*}
\textsf{E}[K_n]
=\sum_{i=1}^{n}\frac{\theta}{\theta+i-1}
\sim\theta\log n
\quad\text{and}\quad
\frac{K_n}{\log n}\longrightarrow\theta
\quad\text{almost surely}
\end{equation*}
as $n\to\infty$ \citep{pitman2006combinatorial}.

\subsection{Pitman--Yor process}

The Pitman--Yor process (PYP) generalizes the DP by introducing
a discount parameter $\sigma$, with $0\leq\sigma<1$ and
$\theta>-\sigma$ \citep{PitmanYor1997,pitman2006combinatorial}.
Its predictive probabilities are
\begin{equation*}
p_j=\frac{n_j-\sigma}{n+\theta}
\quad\text{and}\quad
p_{\mathrm{new}}=\frac{\theta+\sigma k}{n+\theta}.
\end{equation*}
The discount parameter $\sigma$ reduces the predictive weights
of existing blocks from $n_j$ to $n_j-\sigma$ and introduces
a dependence on $k$ in the probability of creating new blocks
whenever $\sigma>0$.

The PYP admits a stick-breaking representation
$G=\sum_{j=1}^{\infty}\pi_j\delta_{\phi_j}
\sim\textsf{PY}(\sigma,\theta,H)$, where
\begin{equation*}
\pi_j=U_j\prod_{\ell=1}^{j-1}(1-U_\ell)
\quad\text{and}\quad
U_j\sim_{\mathrm{ind}}\textsf{Beta}(1-\sigma,\theta+j\sigma),
\qquad j\geq1,
\end{equation*}
with $\sum_{j\geq1}\pi_j=1$ almost surely and
$\phi_j\sim_{\mathrm{iid}}H$ independently of the weights
\citep{PitmanYor1997}.
For non-atomic $H$, ties among
$X_i\mid G\sim_{\mathrm{iid}}G$, $i\geq1$, induce a random
partition whose EPPF follows from the product of sequential
predictive probabilities
\begin{equation*}
p_{\textsf{PYP}}(n_1,\ldots,n_k)
=\frac{\prod_{i=1}^{k-1}(\theta+i\sigma)}
{(\theta+1)_{n-1}}
\prod_{j=1}^{k}(1-\sigma)_{n_j-1}.
\end{equation*}
Thus, the PYP belongs to the Gibbs-type family with coefficients
\begin{equation*}
V_{n,k}=\frac{\prod_{i=1}^{k-1}(\theta+i\sigma)}
{(\theta+1)_{n-1}},
\end{equation*}
recovering the DP when $\sigma=0$.
While $\sigma=0$ yields logarithmic growth in $K_n$, $\sigma>0$
induces polynomial growth, with
\begin{equation*}
\frac{K_n}{n^\sigma}\longrightarrow S_{\sigma,\theta}
\quad\text{almost surely}
\end{equation*}
as $n\to\infty$, where $S_{\sigma,\theta}$ is a strictly positive
and finite random variable \citep{pitman2006combinatorial}.
Hence, $\sigma$ determines the asymptotic rate of block creation,
whereas $\theta$ influences the propensity to form new blocks
and, for $\sigma>0$, the distribution of $S_{\sigma,\theta}$.

\subsection{Gnedin process}

The Gnedin process (GP) extends the DM prior by allowing an unknown
but almost surely finite number $K$ of potential groups, thereby
bridging the fixed number of groups under the DM and the unbounded
growth under the DP and PYP. Specifically, it assumes
\begin{equation*}
p(K=m)=\frac{\gamma(1-\gamma)_{m-1}}{m!},
\qquad m\geq1,\quad \gamma\in(0,1),
\end{equation*}
and $\boldsymbol{\pi}\mid K\sim\textsf{Dirichlet}(1,\ldots,1)$
\citep{GnedinPitman2006,Gnedin2010}.
Conditional on $(K,\boldsymbol{\pi})$, allocations follow
$\xi_i\mid K,\boldsymbol{\pi}\sim_{\mathrm{iid}}
\textsf{Categorical}(\boldsymbol{\pi})$, $i\geq1$.
Integrating out $\boldsymbol{\pi}$ yields the conditional
distribution of the group counts
\begin{equation*}
p(N_1=c_1,\ldots,N_m=c_m\mid K=m)
=\frac{n!\,\Gamma(m)}{\Gamma(n+m)},
\end{equation*}
for nonnegative integers $c_1,\ldots,c_m$ satisfying
$\sum_{j=1}^{m}c_j=n$.
The corresponding conditional EPPF follows from the DM with $\rho=1$
\begin{equation*}
p(n_1,\ldots,n_k\mid K=m)
=m_{(k)}\frac{\Gamma(m)}{\Gamma(n+m)}
\prod_{j=1}^{k}n_j!,
\qquad k\leq m,
\end{equation*}
and is zero otherwise.
Further marginalization over $K$ yields the closed-form EPPF
\begin{align*}
p_{\textsf{GP}}(n_1,\ldots,n_k)
&=\sum_{m=k}^{\infty}
p(n_1,\ldots,n_k\mid K=m)p(K=m)\\
&=\frac{(k-1)!(1-\gamma)_{k-1}(\gamma)_{n-k}}
{(n-1)!(1+\gamma)_{n-1}}
\prod_{j=1}^{k}n_j!.
\end{align*}
Since $n_j!=(2)_{n_j-1}$, the GP belongs to the Gibbs-type
family with $\sigma=-1$ and coefficients
\begin{equation*}
V_{n,k}=\frac{(k-1)!(1-\gamma)_{k-1}(\gamma)_{n-k}}
{(n-1)!(1+\gamma)_{n-1}},
\end{equation*}
yielding the predictive probabilities
\begin{equation*}
p_j=\frac{(n_j+1)(n-k+\gamma)}{n(n+\gamma)}
\quad\text{and}\quad
p_{\mathrm{new}}=\frac{k(k-\gamma)}{n(n+\gamma)}.
\end{equation*}
The parameter $\gamma$ regulates the prior distribution of $K$
and the propensity to create new blocks.
Unlike the DP and PYP, the GP ensures $K_n\leq K$ for every $n$
and $K_n\to K$ almost surely as $n\to\infty$, allowing the number
of occupied blocks to saturate at a finite but random value
without imposing a deterministic upper bound independent of $n$.
Nevertheless, the prior distribution of $K$ has polynomially
decaying tails, since
\begin{equation*}
p(K=m)
=\frac{\gamma\Gamma(m-\gamma)}
{\Gamma(1-\gamma)\Gamma(m+1)}
\sim\frac{\gamma}{\Gamma(1-\gamma)}m^{-(1+\gamma)}
\end{equation*}
as $m\to\infty$. Consequently, although $K$ is almost surely
finite, $\textsf{E}[K]=\infty$ for every $\gamma\in(0,1)$.

\subsection{Mixture of finite mixtures}

The mixture of finite mixtures (MFM) prior generalizes the DM
by assigning an arbitrary probability mass function $p_K(m)$
to the number of potential groups $K\in\{1,2,\ldots\}$
\citep{MillerHarrison2018}.
Conditional on $K$, the allocation probabilities follow
$\boldsymbol{\pi}\mid K\sim\textsf{Dirichlet}(\rho,\ldots,\rho)$,
with fixed $\rho>0$ independent of $K$, and allocations are
generated through
$\xi_i\mid K,\boldsymbol{\pi}\sim_{\mathrm{iid}}
\textsf{Categorical}(\boldsymbol{\pi})$, $i\geq1$.
Marginalizing over $\boldsymbol{\pi}$ and $K$ yields the EPPF
\begin{align*}
p_{\textsf{MFM}}(n_1,\ldots,n_k)
&=\sum_{m=k}^{\infty}
p(n_1,\ldots,n_k\mid K=m)p_K(m)\\
&=\left\{
\sum_{m=k}^{\infty}\frac{m_{(k)}}{(m\rho)_n}p_K(m)
\right\}
\prod_{j=1}^{k}(\rho)_{n_j}.
\end{align*}
Since $(\rho)_{n_j}=\Gamma(n_j+\rho)/\Gamma(\rho)
=\rho(1+\rho)_{n_j-1}$, the EPPF admits the Gibbs-type
representation
\begin{equation*}
p_{\textsf{MFM}}(n_1,\ldots,n_k)
=V_{n,k}\prod_{j=1}^{k}(1+\rho)_{n_j-1},
\end{equation*}
with discount $\sigma=-\rho$ and coefficients
\begin{equation*}
V_{n,k}=\rho^k\sum_{m=k}^{\infty}
\frac{m_{(k)}}{(m\rho)_n}p_K(m).
\end{equation*}
For partitions with positive probability, the corresponding
predictive probabilities are
\begin{equation*}
p_j=(n_j+\rho)\frac{V_{n+1,k}}{V_{n,k}}
\quad\text{and}\quad
p_{\mathrm{new}}=\frac{V_{n+1,k+1}}{V_{n,k}},
\end{equation*}
whose normalization follows from the Gibbs-type recursion
\begin{equation*}
V_{n,k}=(n+k\rho)V_{n+1,k}+V_{n+1,k+1}.
\end{equation*}
Thus, the propensity to create new blocks depends on $p_K$
through the ratio $V_{n+1,k+1}/V_{n,k}$.
Unlike the DP and PYP, the MFM ensures $K_n\leq K$ for every $n$
and $K_n\to K$ almost surely as $n\to\infty$, allowing direct
prior control over the finite limiting number of occupied blocks.
The support of $p_K$ determines whether the number of occupied
blocks is subject to a deterministic upper bound independent of
$n$, with full support on finite partitions whenever $p_K$ has
unbounded support.
Moreover, the MFM recovers the DM when $K$ is fixed and the GP
when $\rho=1$ and $p_K$ follows the corresponding Gnedin prior.

\section{Bayesian stochastic block models}
\label{app:SBMs}

We consider the stochastic block model (SBM) for simple, static,
undirected, binary networks to assess how partition priors
influence community estimation and posterior inference through
collapsed Gibbs and split--merge Markov chain Monte Carlo (MCMC)
sampling \citep{LegramantiEtAl2022}.

\subsection{Model specification}

Let $G=(V,E)$ be an undirected network with $n$ nodes and no
self-loops, represented by the symmetric binary adjacency matrix
$\mathbf{Y}=(y_{i,j})\in\{0,1\}^{n\times n}$, where $y_{i,i}=0$
and $y_{i,j}=1$ indicates an edge between nodes $i$ and $j$.
Under the SBM, edge probabilities depend exclusively on node
memberships in an unknown latent partition $\boldsymbol{\Pi}_n$.
Given a realization $\pi=\{B_1,\ldots,B_k\}$, enumerate its blocks
and define the allocation vector
$\boldsymbol{\xi}=(\xi_1,\ldots,\xi_n)^\top$, where
$\xi_i=h$ if $i\in B_h$ and $n_h=|B_h|$.

Conditional on $\boldsymbol{\xi}$ and the symmetric matrix
of block connection probabilities
$\boldsymbol{\Theta}=(\theta_{h,\ell})\in(0,1)^{k\times k}$,
the upper-triangular adjacency entries satisfy
\begin{equation*}
y_{i,j}\mid\boldsymbol{\xi},\boldsymbol{\Theta}
\sim_{\mathrm{ind}}
\textsf{Bernoulli}(\theta_{\xi_i,\xi_j}),
\qquad 1\leq i<j\leq n,
\end{equation*}
where $\theta_{h,h}$ and $\theta_{h,\ell}$, $h\neq\ell$,
represent within- and between-block connection probabilities,
respectively.
The Bayesian specification is completed by a partition prior
$p(\pi)$ and independent conjugate priors
\begin{equation*}
\theta_{h,\ell}\mid\boldsymbol{\Pi}_n=\pi
\sim_{\mathrm{ind}}\textsf{Beta}(a,b),
\qquad 1\leq h\leq\ell\leq k,
\end{equation*}
with $a,b>0$ and $\theta_{\ell,h}=\theta_{h,\ell}$.

\subsection{Likelihood and collapsed likelihood}

For $1\leq h\leq\ell\leq k$, define the number of observed
edges and possible dyads between blocks $h$ and $\ell$ as
\begin{equation*}
m_{h,\ell}
=\sum_{i<j}y_{i,j}
\mathbb{I}(\{\xi_i,\xi_j\}=\{h,\ell\})
\quad\text{and}\quad
N_{h,\ell}=
\begin{cases}
n_hn_\ell, & h<\ell,\\
\binom{n_h}{2}, & h=\ell.
\end{cases}
\end{equation*}
The likelihood factorizes in terms of these sufficient statistics
for $\boldsymbol{\Theta}$ as
\begin{align*}
p(\mathbf{Y}\mid\pi,\boldsymbol{\Theta})
&=\prod_{1\leq i<j\leq n}
\theta_{\xi_i,\xi_j}^{y_{i,j}}
(1-\theta_{\xi_i,\xi_j})^{1-y_{i,j}}\\
&=\prod_{1\leq h\leq\ell\leq k}
\theta_{h,\ell}^{m_{h,\ell}}
(1-\theta_{h,\ell})^{N_{h,\ell}-m_{h,\ell}}.
\end{align*}
By Beta--Bernoulli conjugacy, integrating out
$\boldsymbol{\Theta}$ yields the collapsed likelihood
\begin{align*}
p(\mathbf{Y}\mid\pi)
&=\int p(\mathbf{Y}\mid\pi,\boldsymbol{\Theta})
p(\boldsymbol{\Theta}\mid\pi)
\,\textsf{d}\boldsymbol{\Theta}\\
&=\prod_{1\leq h\leq\ell\leq k}
\frac{B(a+m_{h,\ell},b+N_{h,\ell}-m_{h,\ell})}
{B(a,b)},
\end{align*}
where $B(\cdot,\cdot)$ denotes the Beta function.
The corresponding conditional posterior distributions are
\begin{equation*}
\theta_{h,\ell}\mid\mathbf{Y},\pi
\sim_{\mathrm{ind}}
\textsf{Beta}(a+m_{h,\ell},b+N_{h,\ell}-m_{h,\ell}),
\qquad 1\leq h\leq\ell\leq k.
\end{equation*}
Marginalizing over $\boldsymbol{\Theta}$ eliminates the
connection probabilities from the MCMC state space and
defines the inferential target directly on the partition space.

\subsection{Posterior distribution}

By Bayes' theorem, the joint posterior satisfies
\begin{equation*}
p(\pi,\boldsymbol{\Theta}\mid\mathbf{Y})
\propto
p(\mathbf{Y}\mid\pi,\boldsymbol{\Theta})
p(\boldsymbol{\Theta}\mid\pi)p(\pi).
\end{equation*}
Integrating out $\boldsymbol{\Theta}$ gives the collapsed
posterior over $\mathcal{P}_{[n]}$, the space of partitions
of $[n]$ into nonempty, unlabeled blocks,
\begin{align*}
p(\pi\mid\mathbf{Y})
&=\frac{p(\mathbf{Y}\mid\pi)p(\pi)}
{\sum_{\pi'\in\mathcal{P}_{[n]}}
p(\mathbf{Y}\mid\pi')p(\pi')}\\
&\propto
p(\pi)\prod_{1\leq h\leq\ell\leq k}
\frac{B(a+m_{h,\ell},b+N_{h,\ell}-m_{h,\ell})}
{B(a,b)},
\end{align*}
where $p(\pi)$ is evaluated through the corresponding EPPF.
The posterior balances data fit through the collapsed likelihood
and structural regularization through the partition prior.
Since $|\mathcal{P}_{[n]}|$ equals the $n$th Bell number,
which grows super-exponentially with $n$
\citep{Stanley1999}, direct enumeration is computationally
infeasible for large networks, motivating MCMC inference.

\subsection{Posterior inference algorithms}

We consider three MCMC samplers targeting the collapsed posterior.
Define the unnormalized posterior mass and its logarithm as
\begin{equation*}
f(\pi)=p(\mathbf{Y}\mid\pi)p(\pi)
\quad\text{and}\quad
\ell(\pi)=\log p(\mathbf{Y}\mid\pi)+\log p(\pi),
\end{equation*}
with $\ell(\pi)=-\infty$ whenever $p(\pi)=0$.
All three samplers operate directly on the space of partitions,
allowing the number of occupied blocks to vary within the
support of the prior.

\subsubsection{Collapsed Gibbs sampler}

Following \citet{Neal2000}, the collapsed Gibbs sampler updates
one node allocation at a time with $\boldsymbol{\Theta}$
integrated out (Algorithm~\ref{alg:collapsed_gibbs}).
Removing node $i$ from the current partition yields
\begin{equation*}
\pi_{-i}
=\{B\setminus\{i\}:B\in\pi\}\setminus\{\emptyset\}
=\{B_1^{-i},\ldots,B_{k_{-i}}^{-i}\},
\end{equation*}
with block sizes $n_h^{-i}=|B_h^{-i}|$.
Let $\pi_{-i}^{(h)}$ denote the partition obtained by assigning
$i$ to $B_h^{-i}$, $h=1,\ldots,k_{-i}$, and let
$\pi_{-i}^{(0)}=\pi_{-i}\cup\{\{i\}\}$ denote the partition
obtained by creating a new singleton block.
The full conditional probabilities are
\begin{align*}
p(\boldsymbol{\Pi}_n=\pi_{-i}^{(h)}
\mid\pi_{-i},\mathbf{Y})
&=\frac{f(\pi_{-i}^{(h)})}
{\sum_{r=0}^{k_{-i}}f(\pi_{-i}^{(r)})}\\
&\propto
p(\mathbf{Y}\mid\pi_{-i}^{(h)})
p(\pi_{-i}^{(h)}),
\qquad h=0,\ldots,k_{-i}.
\end{align*}
Each candidate partition is weighted by its collapsed likelihood
and prior probability.
A complete sweep over all nodes defines a transition kernel
$P_G$ that leaves the collapsed posterior invariant.
Although computationally straightforward, single-node updates
may mix slowly when transitions between posterior modes require
coordinated reallocations of multiple nodes.

\begin{algorithm}[ht]
\caption{Collapsed Gibbs sampler for the Bayesian SBM}
\label{alg:collapsed_gibbs}
\begin{algorithmic}[1]
\Require Adjacency matrix $\mathbf{Y}$, initial partition
$\pi^{(0)}$ with $p(\pi^{(0)})>0$, partition prior $p(\pi)$,
hyperparameters $a,b$, iterations $B$
\Ensure MCMC samples $\{\pi^{(b)}\}_{b=1}^{B}$
\State Initialize $\pi\gets\pi^{(0)}$
\For{$b=1,\ldots,B$}
    \For{each node $i$ in a uniformly random order}
        \State Remove $i$ from its current block,
        deleting the block if empty
        \State Construct candidate partitions
        $\mathcal{C}_i=\{\pi_{-i}^{(h)}:
        h=0,\ldots,k_{-i}\}$
        \State Compute $\ell(\pi')$ for every
        $\pi'\in\mathcal{C}_i$
        \State Sample $\pi$ from $\mathcal{C}_i$ with probabilities
        proportional to $\exp\{\ell(\pi')\}$
    \EndFor
    \State Store $\pi^{(b)}\gets\pi$
\EndFor
\State \Return $\{\pi^{(b)}\}_{b=1}^{B}$
\end{algorithmic}
\end{algorithm}

\subsubsection{Split--merge sampler}

To facilitate transitions between posterior modes, the
split--merge Metropolis--Hastings sampler \citep{JainNeal2004}
proposes simultaneous reallocations of multiple nodes
(Algorithm~\ref{alg:split_merge}).
At each iteration, select an unordered pair of distinct anchor
nodes $A=\{i,j\}$ uniformly at random, independently of the
current partition.
If both anchors belong to the same block, propose splitting
that block into two nonempty blocks separating the anchors.
Otherwise, propose merging their respective blocks.
All remaining blocks are unchanged.

Let $q_A(\pi^\star\mid\pi)$ denote the proposal probability
conditional on the selected anchors.
A proposed partition $\pi^\star$ is accepted with probability
\begin{equation*}
\alpha_A(\pi,\pi^\star)
=\min\left\{
1,
\frac{f(\pi^\star)q_A(\pi\mid\pi^\star)}
{f(\pi)q_A(\pi^\star\mid\pi)}
\right\}.
\end{equation*}
For a deterministic merge conditional on $A$, the corresponding
proposal probability is one.
For a split generated through sequential allocations, its proposal
probability is the product of the allocation probabilities along
the prescribed sequence, provided this sequence uniquely
determines the proposed split.
Otherwise, the probability must account for all sequences
leading to the same partition.

Since anchor selection is independent of the current partition,
its probability cancels from the Metropolis--Hastings ratio.
Proposals outside the prior support are rejected.
The resulting transition kernel $P_{SM}$ leaves the collapsed
posterior invariant, although its mixing efficiency depends
on the design of the split proposal.

\begin{algorithm}[ht]
\caption{Split--merge Metropolis--Hastings sampler}
\label{alg:split_merge}
\begin{algorithmic}[1]
\Require Adjacency matrix $\mathbf{Y}$, initial partition
$\pi^{(0)}$ with $p(\pi^{(0)})>0$, partition prior $p(\pi)$,
hyperparameters $a,b$, proposal mechanism $q_A$, iterations $B$
\Ensure MCMC samples $\{\pi^{(b)}\}_{b=1}^{B}$
\State Initialize $\pi\gets\pi^{(0)}$
\For{$b=1,\ldots,B$}
    \State Select an unordered pair $A=\{i,j\}$ uniformly
    from all distinct node pairs
    \If{$i$ and $j$ belong to the same block}
        \State Propose splitting that block into two
        nonempty blocks separating $i$ and $j$
    \Else
        \State Propose merging the blocks containing $i$ and $j$
    \EndIf
    \State Denote the proposed partition by $\pi^\star$
    \State Compute the log Metropolis--Hastings ratio
    \[
    r=\ell(\pi^\star)-\ell(\pi)
    +\log q_A(\pi\mid\pi^\star)
    -\log q_A(\pi^\star\mid\pi)
    \]
    \State Draw $u\sim\textsf{Uniform}(0,1)$
    \If{$\log u<\min(0,r)$}
        \State Set $\pi\gets\pi^\star$
    \EndIf
    \State Store $\pi^{(b)}\gets\pi$
\EndFor
\State \Return $\{\pi^{(b)}\}_{b=1}^{B}$
\end{algorithmic}
\end{algorithm}

\subsubsection{Hybrid sampler}

To combine local refinement with global exploration, the hybrid
sampler randomly selects between a complete collapsed Gibbs sweep
and a split--merge move with fixed probability $p_G\in(0,1)$
(Algorithm~\ref{alg:hybrid_sampler}).
At iteration $b$, draw $S_b\sim\textsf{Bernoulli}(p_G)$,
independently of the current partition, and apply $P_G$ if
$S_b=1$ or $P_{SM}$ otherwise.
The resulting mixture transition kernel is
\begin{equation*}
P_H(\pi,\pi')
=p_GP_G(\pi,\pi')
+(1-p_G)P_{SM}(\pi,\pi').
\end{equation*}
Since both component kernels leave $p(\pi\mid\mathbf{Y})$
invariant, so does $P_H$.
Moreover, under a partition prior with full support on
$\mathcal{P}_{[n]}$, the collapsed likelihood and all Gibbs
allocation probabilities are strictly positive.
Any partition can therefore be reached through a finite
sequence of single-node reallocations, and every partition
has a positive probability of remaining unchanged.
Consequently, $P_G$ is irreducible and aperiodic.

Since $p_G>0$, the hybrid kernel inherits these properties.
Thus, on the finite partition space, $P_H$ is ergodic and
converges to the collapsed posterior from any initialization.
For priors with restricted support, the same conclusion holds
provided that the supported partitions remain connected through
single-node reallocations, as under the DM with a fixed upper
bound on the number of blocks.

\begin{algorithm}[ht]
\caption{Hybrid Gibbs and split--merge sampler}
\label{alg:hybrid_sampler}
\begin{algorithmic}[1]
\Require Adjacency matrix $\mathbf{Y}$, initial partition
$\pi^{(0)}$ with $p(\pi^{(0)})>0$, partition prior $p(\pi)$,
hyperparameters $a,b$, proposal mechanism $q_A$, iterations $B$,
Gibbs probability $p_G$
\Ensure MCMC samples $\{\pi^{(b)}\}_{b=1}^{B}$
\State Initialize $\pi\gets\pi^{(0)}$
\For{$b=1,\ldots,B$}
    \State Draw $S_b\sim\textsf{Bernoulli}(p_G)$
    \If{$S_b=1$}
        \State Perform one complete collapsed Gibbs sweep
        using Algorithm~\ref{alg:collapsed_gibbs}
    \Else
        \State Perform one split--merge move
        using Algorithm~\ref{alg:split_merge}
    \EndIf
    \State Store $\pi^{(b)}\gets\pi$
\EndFor
\State \Return $\{\pi^{(b)}\}_{b=1}^{B}$
\end{algorithmic}
\end{algorithm}

\section{Mathematical proofs}

\subsection{Proof of Proposition~\ref{proposition:simplexW}
(Normalization and positivity)}
\label{app:proof:simplexW}

Since each group participates in $M-1$ competitions and each
competition produces exactly one winner,
$\sum_{j=1}^{M}D_j=\binom{M}{2}=M(M-1)/2$. Consequently,
\begin{align*}
\sum_{j=1}^{M}W_j
&=\sum_{j=1}^{M}\left\{
\frac{1-\omega}{M}+\frac{\omega(1+2D_j)}{M^2}
\right\}\\
&=1-\omega+\frac{\omega}{M^2}
\left(M+2\sum_{j=1}^{M}D_j\right)\\
&=1-\omega+\frac{\omega}{M^2}\{M+M(M-1)\}\\
&=1.
\end{align*}
Moreover, since $D_j\geq0$ and $\omega\in[0,1]$,
\begin{equation*}
W_j\geq\frac{1-\omega}{M}+\frac{\omega}{M^2}>0,
\qquad j=1,\ldots,M.
\end{equation*}
Therefore, $\boldsymbol{W}$ belongs to the relative interior of the
$(M-1)$-dimensional probability simplex.
\hfill$\square$

\subsection{Proof of Proposition~\ref{proposition:weight-moments}
(Conditional moments of the weights)}
\label{app:proof:weight-moments}

Since $D_j\mid M\sim\textsf{Binomial}(M-1,1/2)$,
the conditional moments of $W_j$ follow directly from its
affine dependence on $D_j$. Specifically,
\begin{align*}
\textsf{E}[W_j\mid M]
&=\frac{1-\omega}{M}+\frac{\omega}{M^2}
\left\{1+2\textsf{E}[D_j\mid M]\right\}\\
&=\frac{1-\omega}{M}+\frac{\omega}{M}
=\frac{1}{M},
\end{align*}
and
\begin{equation*}
\textsf{Var}[W_j\mid M]
=\frac{4\omega^2}{M^4}\textsf{Var}[D_j\mid M]
=\frac{\omega^2(M-1)}{M^4}.
\end{equation*}
For distinct groups $j<\ell$, their victory counts share only
the outcome of their mutual competition. By conditional
independence of all remaining competition outcomes,
\begin{equation*}
\textsf{Cov}[D_j,D_\ell\mid M]
=\textsf{Cov}[T_{j,\ell},1-T_{j,\ell}\mid M]
=-\textsf{Var}[T_{j,\ell}\mid M]
=-\frac14.
\end{equation*}
Therefore,
\begin{equation*}
\textsf{Cov}[W_j,W_\ell\mid M]
=\frac{4\omega^2}{M^4}\textsf{Cov}[D_j,D_\ell\mid M]
=-\frac{\omega^2}{M^4}.
\end{equation*}
The result follows by symmetry for every $j\neq\ell$.
\hfill$\square$

\subsection{Proof of Proposition~\ref{proposition:exchangeability}
(Exchangeability)}
\label{app:proof:exchangeability}

Let $\tau$ be an arbitrary permutation of $[n]$ and
$\pi\in\mathcal{P}_{[n]}$. Conditional on $(M,\boldsymbol{W})$,
the iid allocation variables satisfy
\begin{equation*}
p(\xi_1=x_1,\ldots,\xi_n=x_n\mid M,\boldsymbol{W})
=\prod_{i=1}^{n}W_{x_i}
=\prod_{i=1}^{n}W_{x_{\tau^{-1}(i)}},
\end{equation*}
for every $(x_1,\ldots,x_n)\in\{1,\ldots,M\}^n$.
Marginalizing over $(M,\boldsymbol{W})$ establishes the
exchangeability of the allocation vector $\boldsymbol{\xi}$.
Since permuting the allocation indices induces the corresponding
permutation of the partition, summing over all allocations
that induce $\pi$ yields
\begin{equation*}
p(\boldsymbol{\Pi}_n=\pi)
=p(\boldsymbol{\Pi}_n=\tau(\pi)),
\end{equation*}
where $\tau(\pi)$ denotes the partition obtained by applying
$\tau$ to every element of each block.
Hence, $\boldsymbol{\Pi}_n$ is exchangeable.
\hfill$\square$

\subsection{Proof of Proposition~\ref{proposition:projective-consistency}
(Projective consistency)}
\label{app:proof:projective-consistency}

Define the restriction operator
$\rho_{n+1\to n}:\mathcal{P}_{[n+1]}\to\mathcal{P}_{[n]}$ by
\begin{equation*}
\rho_{n+1\to n}(\pi)
=\{B\setminus\{n+1\}:B\in\pi\}\setminus\{\emptyset\}.
\end{equation*}
Conditional on $(M,\boldsymbol{W})$, marginalizing over
$\xi_{n+1}$ yields
\begin{align*}
&\sum_{j=1}^{M}
p(\xi_1=x_1,\ldots,\xi_n=x_n,\xi_{n+1}=j
\mid M,\boldsymbol{W})\\
&\qquad=
\left(\prod_{i=1}^{n}W_{x_i}\right)
\sum_{j=1}^{M}W_j
=\prod_{i=1}^{n}W_{x_i},
\end{align*}
where the last equality follows from
Proposition~\ref{proposition:simplexW}.
Moreover, since all partitions are constructed from a common
infinite allocation sequence, restricting
$\boldsymbol{\Pi}_{n+1}$ is equivalent to removing the last
allocation. Consequently,
\begin{equation*}
\rho_{n+1\to n}(\boldsymbol{\Pi}_{n+1})
=\boldsymbol{\Pi}_n
\qquad\text{almost surely},
\end{equation*}
which establishes projective consistency.
\hfill$\square$

\subsection{Proof of Proposition~\ref{proposition:support}
(Full support)}
\label{app:proof:support}

Let $\pi\in\mathcal{P}_{[n]}$ have $k$ blocks.
Under the shifted Poisson prior,
$p(M=k)=e^{-\theta}\theta^{k-1}/(k-1)!>0$.
Conditional on $M=k$, all allocation weights satisfy
$W_j\geq\delta_k=(1-\omega)/k+\omega/k^2>0$
by Proposition~\ref{proposition:simplexW}.
Summing over the $k!$ bijective assignments of blocks to group
labels therefore yields
\begin{equation*}
p(\boldsymbol{\Pi}_n=\pi)
\geq p(M=k)\,k!\,\delta_k^n>0.
\end{equation*}
Hence, the PCPP has full support on $\mathcal{P}_{[n]}$.
\hfill$\square$

\subsection{Proof of Proposition~\ref{prop:pcpp-eppf}
(Exchangeable partition probability function)}
\label{app:proof:pcpp-eppf}

Let $\pi=\{B_1,\ldots,B_k\}\in\mathcal{P}_{[n]}$ have block
sizes $n_r=|B_r|$, $r=1,\ldots,k$.
Conditional on $(M,\boldsymbol{W})$ with $M=m\geq k$,
summing over all injective assignments of blocks to group labels
yields
\begin{equation*}
p(\boldsymbol{\Pi}_n=\pi\mid M=m,\boldsymbol{W})
=\sum_{\substack{1\leq a_1,\ldots,a_k\leq m\\
a_1,\ldots,a_k\ \mathrm{distinct}}}
\prod_{r=1}^{k}W_{a_r}^{n_r},
\end{equation*}
and zero otherwise. Since the independent fair competitions
are invariant under permutations of group labels,
$\boldsymbol{W}\mid M$ is exchangeable. Hence, the
$m_{(k)}=m!/(m-k)!$ injective assignments have identical
expected contributions, giving
\begin{equation*}
p(\boldsymbol{\Pi}_n=\pi\mid M=m)
=m_{(k)}\textsf{E}\left[
\prod_{r=1}^{k}W_r^{n_r}\,\middle|\,M=m
\right].
\end{equation*}
Substituting $W_r=\delta_M+b_MD_r$ and marginalizing over
the shifted Poisson distribution of $M$ yields
\begin{align*}
p_{\textsf{PCPP}}(n_1,\ldots,n_k)
&=\sum_{m=k}^{\infty}p(M=m)\,m_{(k)}
\textsf{E}\left[
\prod_{r=1}^{k}(\delta_M+b_MD_r)^{n_r}
\,\middle|\,M=m
\right]\\
&=e^{-\theta}\sum_{m=k}^{\infty}
\frac{m\theta^{m-1}}{(m-k)!}
\textsf{E}\left[
\prod_{r=1}^{k}(\delta_M+b_MD_r)^{n_r}
\,\middle|\,M=m
\right].
\end{align*}
Reindexing the sum with $j=m-k$ establishes
\eqref{eq:pcpp-eppf-explicit-full}.
\hfill$\square$

\subsection{Proof of Proposition~\ref{prop:pcpp-predictive}
(Predictive distribution)}
\label{app:proof:pcpp-predictive}

Let $\pi=\{B_1,\ldots,B_k\}$ be a realization of
$\boldsymbol{\Pi}_n$. Denote by
\begin{equation*}
\pi^{(r)}
=(\pi\setminus\{B_r\})\cup\{B_r\cup\{n+1\}\},
\qquad r=1,\ldots,k,
\end{equation*}
the partition obtained by adding individual $n+1$ to block $B_r$,
and by $\pi^{(\mathrm{new})}=\pi\cup\{\{n+1\}\}$ the partition
obtained by creating a new singleton block.
Under the common allocation sequence, each of these extensions
restricts almost surely to $\pi$. Therefore, by conditional
probability,
\begin{equation*}
p_r=
\frac{p(\boldsymbol{\Pi}_{n+1}=\pi^{(r)})}
{p(\boldsymbol{\Pi}_n=\pi)}
\quad\text{and}\quad
p_{\mathrm{new}}=
\frac{p(\boldsymbol{\Pi}_{n+1}=\pi^{(\mathrm{new})})}
{p(\boldsymbol{\Pi}_n=\pi)},
\end{equation*}
which, by exchangeability, yield
\eqref{eq:pcpp-predictive-existing} and
\eqref{eq:pcpp-predictive-new}, respectively.
Full support (Proposition~\ref{proposition:support}) ensures
that these ratios are well defined and strictly positive.
Finally, since the $k+1$ extensions are mutually exclusive
and exhaustive conditional on $\boldsymbol{\Pi}_n=\pi$,
\begin{equation*}
\sum_{r=1}^{k}p_r+p_{\mathrm{new}}=1.
\end{equation*}
\hfill$\square$

\subsection{Proof of Proposition~\ref{prop:kn-moments}
(Distribution and moments of \texorpdfstring{$K_n$}{Kn})}
\label{app:proof:kn-moments}

Conditional on $(M,\boldsymbol{W})$, the occupation counts follow
a multinomial distribution.

\textit{(i) Probability mass function.}
For a subset $A\subseteq[M]$ with $|A|=k$, the
inclusion--exclusion principle yields
\begin{equation*}
p(\{j:N_j(n)>0\}=A\mid M,\boldsymbol{W})
=\sum_{B\subseteq A}(-1)^{k-|B|}
\left(\sum_{r\in B}W_r\right)^n.
\end{equation*}
By conditional exchangeability of $\boldsymbol{W}$ given $M$,
all subsets of size $j$ have identical expected contributions.
Marginalizing over $\boldsymbol{W}$ and summing over the
$\binom{M}{k}$ possible sets of occupied groups gives
\begin{equation*}
p(K_n=k\mid M)
=\binom{M}{k}\sum_{j=0}^{k}(-1)^{k-j}\binom{k}{j}
\textsf{E}\left[
\left(\sum_{r=1}^{j}W_r\right)^n
\,\middle|\,M
\right],
\end{equation*}
for $1\leq k\leq\min(n,M)$, and zero otherwise.
Marginalizing over $M$ yields the unconditional distribution.

\textit{(ii) Expected number of occupied blocks.}
Since $K_n=\sum_{j=1}^{M}\mathbb{I}(N_j(n)>0)$ and
$p(N_j(n)=0\mid M,\boldsymbol{W})=(1-W_j)^n$,
\begin{equation*}
\textsf{E}[K_n\mid M,\boldsymbol{W}]
=\sum_{j=1}^{M}\{1-(1-W_j)^n\}.
\end{equation*}
Marginalizing over $\boldsymbol{W}$ and using conditional
exchangeability gives
\begin{equation*}
\textsf{E}[K_n\mid M]
=M\left\{1-\textsf{E}[(1-W_1)^n\mid M]\right\}.
\end{equation*}
The law of total expectation yields
$\textsf{E}[K_n]=\textsf{E}[\textsf{E}[K_n\mid M]]$.

\textit{(iii) Conditional variance.}
Let $I_j(n)=\mathbb{I}(N_j(n)>0)$,
$q_j=(1-W_j)^n$, and $q_{j,\ell}=(1-W_j-W_\ell)^n$.
Then
\begin{equation*}
\textsf{Var}[I_j(n)\mid M,\boldsymbol{W}]
=q_j(1-q_j).
\end{equation*}
For distinct groups $j$ and $\ell$, inclusion--exclusion gives
\begin{equation*}
p(I_j(n)=1,I_\ell(n)=1\mid M,\boldsymbol{W})
=1-q_j-q_\ell+q_{j,\ell}.
\end{equation*}
Consequently,
\begin{align*}
\textsf{Cov}[I_j(n),I_\ell(n)\mid M,\boldsymbol{W}]
&=1-q_j-q_\ell+q_{j,\ell}-(1-q_j)(1-q_\ell)\\
&=q_{j,\ell}-q_jq_\ell.
\end{align*}
Substituting these expressions into the variance of
$K_n=\sum_{j=1}^{M}I_j(n)$ establishes
\eqref{eq:kn-variance-conditional}.
\hfill$\square$

\subsection{Proof of Proposition~\ref{prop:kn-asymptotic-saturation}
(Asymptotic saturation)}
\label{app:proof:kn-saturation}

Conditional on $M=m$, the weights satisfy $W_j\geq\delta_m>0$
for every $j=1,\ldots,m$. Consequently,
\begin{equation*}
p(N_j(n)=0\mid M=m)
=\textsf{E}[(1-W_j)^n\mid M=m]
\leq(1-\delta_m)^n.
\end{equation*}
Since
\begin{equation*}
\sum_{n=1}^{\infty}p(N_j(n)=0\mid M=m)
\leq\sum_{n=1}^{\infty}(1-\delta_m)^n
=\frac{1-\delta_m}{\delta_m}<\infty,
\end{equation*}
the first Borel--Cantelli lemma ensures that each group is
unoccupied only finitely often, almost surely conditional on
$M=m$. Since $M$ is almost surely finite, it follows that
$K_n=M$ for all sufficiently large $n$, almost surely.
In particular, $K_n\to M$ almost surely.

Moreover, $K_n\leq M$ and $\textsf{E}[M]=1+\theta<\infty$.
Applying the dominated convergence theorem conditionally and
unconditionally yields
\begin{equation*}
\lim_{n\to\infty}\textsf{E}[K_n\mid M]=M
\quad\text{almost surely}
\quad\text{and}\quad
\lim_{n\to\infty}\textsf{E}[K_n]
=\textsf{E}[M]=1+\theta.
\end{equation*}
\hfill$\square$

\subsection{Proof of Proposition~\ref{prop:concentration}
(Expected limiting concentration)}
\label{app:proof:concentration}

By conditional exchangeability of $\boldsymbol{W}$ given $M$,
\begin{equation*}
\textsf{E}\left[\sum_{j=1}^{M}W_j^2\,\middle|\,M\right]
=M\,\textsf{E}[W_1^2\mid M].
\end{equation*}
Using the conditional moments established in
Proposition~\ref{proposition:weight-moments},
\begin{align*}
M\,\textsf{E}[W_1^2\mid M]
&=M\left\{
\textsf{Var}[W_1\mid M]
+\textsf{E}[W_1\mid M]^2
\right\}\\
&=M\left\{
\frac{\omega^2(M-1)}{M^4}+\frac{1}{M^2}
\right\}\\
&=\frac{1}{M}+\frac{\omega^2(M-1)}{M^3},
\end{align*}
which establishes \eqref{eq:expected-concentration-conditional}.
The law of total expectation then yields
\eqref{eq:expected-concentration-unconditional}.
\hfill$\square$

\subsection{Proof of Proposition~\ref{prop:singletons}
(Expected number of singletons)}
\label{app:proof:singletons}

Since $N_j(n)\mid M,\boldsymbol{W}\sim\textsf{Binomial}(n,W_j)$,
\begin{equation*}
p(N_j(n)=1\mid M,\boldsymbol{W})
=nW_j(1-W_j)^{n-1},
\end{equation*}
with $(1-W_j)^0=1$ when $n=1$.
By linearity of expectation,
\begin{equation*}
\textsf{E}[K_n^{(1)}\mid M,\boldsymbol{W}]
=n\sum_{j=1}^{M}W_j(1-W_j)^{n-1}.
\end{equation*}
Marginalizing over $\boldsymbol{W}$ and using conditional
exchangeability yields
\begin{equation*}
\textsf{E}[K_n^{(1)}\mid M]
=nM\,\textsf{E}[W_1(1-W_1)^{n-1}\mid M],
\end{equation*}
which establishes \eqref{eq:expected-singletons}.
\hfill$\square$

\subsection{Proof of Proposition~\ref{prop:pcpp-alpha-m}
(Moment-matching concentration parameter)}
\label{app:proof:alpha-m}

For $m\geq2$, the symmetric Dirichlet distribution satisfies
\begin{equation*}
\textsf{E}[\widetilde{W}_j\mid M=m]=\frac{1}{m}
\quad\text{and}\quad
\textsf{Var}[\widetilde{W}_j\mid M=m]
=\frac{m-1}{m^2(m\alpha_m+1)}.
\end{equation*}
Matching this variance to that of the exact PCPP weights
(Proposition~\ref{proposition:weight-moments}) gives
\begin{equation*}
\frac{m-1}{m^2(m\alpha_m+1)}
=\frac{\omega^2(m-1)}{m^4}.
\end{equation*}
For $\omega\in(0,1]$, solving for $\alpha_m$ yields the unique
positive solution
\begin{equation*}
\alpha_m=\frac{m}{\omega^2}-\frac{1}{m}.
\end{equation*}
Furthermore, by exchangeability and the simplex constraint
$\sum_{j=1}^{m}\widetilde{W}_j=1$,
\begin{equation*}
\textsf{Cov}[\widetilde{W}_j,\widetilde{W}_\ell\mid M=m]
=-\frac{\textsf{Var}[\widetilde{W}_j\mid M=m]}{m-1}
=-\frac{\omega^2}{m^4},
\qquad j\neq\ell.
\end{equation*}
Finally, as $\omega\downarrow0$, $\alpha_m\to\infty$ and the
Dirichlet distribution concentrates at the uniform weight vector
$(1/m,\ldots,1/m)^\top$, recovering the exact PCPP weights.
\hfill$\square$

\subsection{Proof of Proposition~\ref{prop:pcpp-dirichlet-eppf}
(Approximate EPPF under Dirichlet moment matching)}
\label{app:proof:dirichlet-eppf}

Let $\pi=\{B_1,\ldots,B_k\}$ have block sizes $n_r=|B_r|$,
$r=1,\ldots,k$. Conditional on $(M,\widetilde{\boldsymbol{W}})$
with $M=m\geq k$, the probability of assigning these blocks
to distinct group labels $(j_1,\ldots,j_k)$ is
$\prod_{r=1}^{k}\widetilde{W}_{j_r}^{n_r}$.
For $m\geq2$ and $\omega>0$, integrating over the symmetric
Dirichlet distribution and accounting for the $m_{(k)}$
injective assignments yields
\begin{align*}
\widetilde{p}_{\textsf{D}}(n_1,\ldots,n_k\mid M=m)
&=m_{(k)}
\textsf{E}\left[
\prod_{r=1}^{k}\widetilde{W}_r^{n_r}
\,\middle|\,M=m
\right]\\
&=m_{(k)}
\frac{\Gamma(m\alpha_m)}{\Gamma(m\alpha_m+n)}
\prod_{r=1}^{k}
\frac{\Gamma(\alpha_m+n_r)}{\Gamma(\alpha_m)},
\end{align*}
which establishes \eqref{eq:pcpp-dirichlet-eppf-gamma}.
Using the identity
$\Gamma(x+p)/\Gamma(x)=\prod_{i=0}^{p-1}(x+i)$
and $c_m=(m\alpha_m)^{-1}$ gives
\begin{align*}
\widetilde{p}_{\textsf{D}}(n_1,\ldots,n_k\mid M=m)
&=m_{(k)}
\frac{\prod_{r=1}^{k}\prod_{i=0}^{n_r-1}(\alpha_m+i)}
{\prod_{i=0}^{n-1}(m\alpha_m+i)}\\
&=\frac{m_{(k)}}{m^n}
\frac{\prod_{r=1}^{k}\prod_{i=0}^{n_r-1}(1+mc_mi)}
{\prod_{i=0}^{n-1}(1+c_mi)},
\end{align*}
establishing \eqref{eq:pcpp-dirichlet-eppf-product}.
When $\omega=0$, the weights are uniform and the conditional
EPPF reduces to $m_{(k)}/m^n$. When $m=1$, the partition
consists of a single block almost surely. Both cases are
accommodated by the product representation with $c_m=0$.

Finally, marginalizing over the shifted Poisson prior yields
\begin{align*}
\widetilde{p}_{\textsf{PCPP}}(n_1,\ldots,n_k)
&=\sum_{m=k}^{\infty}p(M=m)
\widetilde{p}_{\textsf{D}}(n_1,\ldots,n_k\mid M=m)\\
&=e^{-\theta}\sum_{m=k}^{\infty}
\frac{\theta^{m-1}}{(m-1)!}
\widetilde{p}_{\textsf{D}}(n_1,\ldots,n_k\mid M=m).
\end{align*}
Reindexing the sum with $j=m-k$ establishes
\eqref{eq:pcpp-dirichlet-eppf-marginal}.
\hfill$\square$

\subsection{Proof of Proposition~\ref{prop:pcpp-dirichlet-predictive}
(Approximate predictive distribution)}
\label{app:proof:dirichlet-predictive}

For $m\geq\max(2,k)$ and $\omega>0$, ratios of consecutive
conditional EPPFs, or equivalently Dirichlet--multinomial
conjugacy, yield
\begin{equation*}
\widetilde{p}_r(m)
=\frac{\alpha_m+n_r}{m\alpha_m+n}
=\frac{1/m+c_mn_r}{1+c_mn},
\end{equation*}
where the last equality follows from $c_m=(m\alpha_m)^{-1}$.
Summing the predictive probabilities over the $m-k$ unoccupied
groups gives
\begin{equation*}
\widetilde{p}_{\mathrm{new}}(m)
=\frac{(m-k)\alpha_m}{m\alpha_m+n}
=\frac{1-k/m}{1+c_mn},
\end{equation*}
establishing \eqref{eq:dirichlet-predictive-existing} and
\eqref{eq:dirichlet-predictive-new}, respectively.
These expressions also hold when $\omega=0$ or $m=1$
under the convention $c_m=0$ for these cases.
Since $\sum_{r=1}^{k}n_r=n$,
\begin{equation*}
\sum_{r=1}^{k}\widetilde{p}_r(m)
+\widetilde{p}_{\mathrm{new}}(m)
=\frac{k/m+c_mn+1-k/m}{1+c_mn}=1.
\end{equation*}

By Bayes' theorem, the posterior distribution of $M$ given
$\boldsymbol{\Pi}_n=\pi$ is
\begin{equation*}
q_m
=\frac{p(M=m)
\widetilde{p}_{\textsf{D}}(n_1,\ldots,n_k\mid M=m)}
{\widetilde{p}_{\textsf{PCPP}}(n_1,\ldots,n_k)},
\qquad m\geq k.
\end{equation*}
The law of total probability therefore yields
\begin{equation*}
\widetilde{p}_r
=\sum_{m=k}^{\infty}\widetilde{p}_r(m)q_m
\quad\text{and}\quad
\widetilde{p}_{\mathrm{new}}
=\sum_{m=k}^{\infty}\widetilde{p}_{\mathrm{new}}(m)q_m.
\end{equation*}
Since $\sum_{m=k}^{\infty}q_m=1$, the marginal predictive
probabilities also sum to one.
\hfill$\square$

\end{document}